%% file: main.tex
\PassOptionsToPackage{
breaklinks,
}
{hyperref}
\documentclass[letterpaper,twocolumn,10pt]{article}
\usepackage{usenix}

\providecommand{\SubmitBegin}[1]{}
\providecommand{\SubmitEnd}[1]{}

\usepackage{url}

\usepackage{color}
\usepackage{float}
\usepackage{setspace}
\usepackage{booktabs}
\usepackage{outlines}
\usepackage[inline]{enumitem}
\usepackage{placeins}
\usepackage{epsfig}
\usepackage{wrapfig}
\usepackage{rotating}
\usepackage{tikz}
\usetikzlibrary{automata,calc,arrows,arrows.meta,shapes,positioning,matrix,decorations.pathreplacing,math,patterns}
\usepackage{amsfonts}
\usepackage{amsmath}
\usepackage{authblk}
\usepackage{mathtools}
\allowdisplaybreaks[2]
\usepackage{latexsym}
\usepackage{graphics}
\usepackage{graphicx}
\graphicspath{ {figures/} }
\usepackage{fancyhdr}
\usepackage{xspace}
\usepackage{url}
\usepackage{adjustbox}
\usepackage{multirow}
\usepackage{dashbox}
\usepackage[font=small]{caption}
\usepackage{boldline}
\usepackage{array}
\usepackage{pgfplots}
\usepackage{pgfplotstable}
\usepgfplotslibrary{colorbrewer}
\usepackage{siunitx}
\usepackage{subcaption}
\usepackage{listings}
\usepackage{blkarray}
\usepackage{mathtools}
\usepackage{pgfplots}
\usepackage{bm}
\usepackage[noend]{algpseudocode}
\usepackage{dsfont}
\usepackage{algorithm}
\usepackage{amsthm} \usepackage{pifont}
\usepackage{catchfile}

\newlength{\saveparindent}
\newlength{\saveparskip}
\newcounter{ctr}

\newcounter{ectr}

\newenvironment{newitemize}{\begin{list}{\mbox{}\hspace{0pt}$\bullet$\hfill}{\labelwidth=7pt\labelsep=5pt \leftmargin=12pt \topsep=3pt\setlength{\listparindent}{\saveparindent}\setlength{\parsep}{\saveparskip}\setlength{\itemsep}{3pt} }}{\end{list}}

\newenvironment{algoenum}{\begin{list}{\arabic{ctr}:}{\usecounter{ctr}
\labelwidth=10pt
\labelsep=3pt
\leftmargin=12pt
\topsep=0pt
\partopsep=0pt
\itemsep=2pt
\parsep=0pt
\setlength{\listparindent}{\saveparindent}\setlength{\parsep}{\saveparskip}}}{\end{list}\vspace{8pt}}

\newenvironment{centerlist}{\begin{list}{\mbox{}}{\labelwidth=0pt\labelsep=0pt \leftmargin=0pt \topsep=10pt\setlength{\listparindent}{\saveparindent}\setlength{\parsep}{\saveparskip}\setlength{\itemsep}{10pt} }}{\end{list}}

 \newcommand{\Sys}{PPE\xspace}
\newcommand{\sys}{PPE\xspace}

\newcommand{\secureboot}{attestable boot\xspace}

\newcommand{\OS}{OS\xspace}

\newcommand{\pubinput}{\textit{in}\xspace}
\newcommand{\puboutput}{\textit{out}\xspace}

\newcommand{\cloudpk}{\ensuremath{pk_c}\xspace}

\newcommand{\attestationkey}{\ensuremath{pk_a}\xspace}

\newcommand{\quotekernel}{\ensuremath{Q_K}\xspace}

\newcommand{\certakey}{\ensuremath{C_{a,c}}\xspace}

\newcommand{\thequote}{\ensuremath{Q_{\fsimage,f,\pubinput,\puboutput}}\xspace}

\newcommand{\namespace}{\ensuremath{Z}\xspace}
\newcommand{\fsimage}{\ensuremath{V}\xspace}

\newcommand{\syskernel}{\sys-modified kernel\xspace}
\newcommand{\sysutility}{prover-utility\xspace}
\newcommand{\sysinterfacelong}{\texttt{/sys/kernel/security/ppe/submit\_task}\xspace}
\newcommand{\sysinterface}{\texttt{submit\_task}\xspace}
\newcommand{\thethread}{\ensuremath{T}\xspace}
\newcommand{\fsimagedisk}{\mbox{fs-image}\xspace}
\newcommand{\fsimageram}{\mbox{fs-image-imm}\xspace}

\newcommand{\mnttask}{\texttt{/mnt/task}\xspace}

\newcommand{\dependencycomplete}{dependency-complete\xspace}

\newcommand{\createkey}{\textbf{create\_key}()}
\newcommand{\createkeynoparens}{\textbf{create\_key}}
\newcommand{\extend}[2]{\textbf{\mbox{extend}}(#1, #2)}
\newcommand{\extendnoargs}{\textbf{\mbox{extend}}}
\newcommand{\tpmquote}[2]{\textbf{quote}(#1, #2)}
\newcommand{\tpmquotenoargs}{\textbf{quote}}
\newcommand{\reset}[1]{\textbf{reset}(#1)}
\newcommand{\resetnoargs}{\textbf{\mbox{reset}}}
\newcommand{\certify}[1]{\textbf{\mbox{certify}}(#1)}
\newcommand{\certifynoargs}{\textbf{\mbox{certify}}}

\newcommand{\entrypoint}{path\xspace}

\newcommand{\circlednum}[1]{\ding{\numexpr191+#1\relax}\xspace}

\newcommand{\procedurev}[1]{\underline{{#1}:}\smallskip}

\newcommand{\sysattestation}{attestation routines\xspace}

\newcommand{\normalbaseline}{Unproved\xspace}
\newcommand{\teebaseline}{TEE-min-cost\xspace}
\newcommand{\zkpbaseline}{ZKP\xspace}

\newcommand{\jwtbench}{JWT\xspace}
\newcommand{\ssdobenchssdo}{AE-SSDO\xspace}
\newcommand{\ssdobenchlp}{AE-LP\xspace}
\newcommand{\unsatbench}{UNSAT\xspace}

\newcommand{\pcrtwentythree}{PCR~23\xspace}
 
\newcommand{\numLocPatch}{2104}
\newcommand{\numLocProverBash}{134}
\newcommand{\numLocProverGo}{62}
\newcommand{\numLocVerifier}{149}
\newcommand{\numLocJwtRust}{78}
\newcommand{\numLocSsdoSetup}{30}
\newcommand{\numLocSsdoModified}{35}
\newcommand{\numTeeCvMin}{0.78}
\newcommand{\numTeeCvMax}{18}
\newcommand{\numPPENormalMax}{9.0}
\newcommand{\numPPEUnderTeeMin}{12}
\newcommand{\numPPEUnderTeeMax}{66}
\newcommand{\numNormalDaySpread}{10.6}
\newcommand{\numSynthConst}{0.28}
\newcommand{\numSynthI}{4.500}
\newcommand{\numSynthH}{0.001}
\newcommand{\numSynthO}{4.666}
\newcommand{\numSynthW}{1.0018}
\newcommand{\numSynthRsq}{0.999}
\newcommand{\numSynthRmse}{60}
\newcommand{\numSynthPack}{776\,KB}
\newcommand{\numSynthVerifierFixed}{36.85}
\newcommand{\numSynthVerifierSlope}{0.7634}
\newcommand{\numSynthVerifierRsq}{0.999}
\newcommand{\numSynthVerifierRmse}{20.8}

\title{\sys{}: Pragmatic proofs of execution integrity}
\author{Yuxia Zhan, Zachary DeStefano, and Michael Walfish}
\affil{Department of Computer Science, Courant Institute, NYU}

\date{}

\begin{document}
\SubmitBegin{core-submit}
\maketitle

\pagestyle{plain}

\paragraph{Abstract.}
Imagine that you want to prove that you used cloud
infrastructure to run a particular intensive computation, on some input,
which produced some output. Ideally you could produce a short
certificate that anyone could \emph{check}, without
re-executing your computation.
Although cryptographers and systems
security researchers have considered related questions,
we argue that there is no solution 
that works with today's clouds, supports computations that are large
enough to require the resources of a whole machine,
and makes proving convenient.
We attempt to fill that void, with
the design, implementation, and experimental evaluation of
\emph{\sys{}}. \Sys assumes that a cloud provider is trusted because 
prior approaches often assume that too, despite rhetoric to the
contrary. \Sys composes vTPMs and existing OS security
into a novel synthesis. Evaluation results demonstrate that \sys is
compatible with today's cloud infrastructure, creates proofs
orders of magnitude more cheaply than cryptographic alternatives, and
requires less trust and imposes less overhead than solutions built on TEE hardware.
 \section{Introduction and motivation}
\label{s:intro}

Suppose you have a specific computation, and specific inputs, and you
want to prove that the output of running \emph{that} computation on
\emph{those} inputs is a certain value. The computation might be
intensive, or it might rely on auxiliary inputs that are inaccessible or
secret, for instance a database for which a digest is known but whose
contents are not. So you want your proof to take the form of a short
certificate that anyone can check without re-executing the computation
and without having access to the inaccessible inputs.

Such proofs would yield various applications. 
Consider 
\emph{zero-knowledge proofs~(ZKPs)}~\cite{goldwasser89knowledge}, a family
of cryptographic protocols that in principle enable the picture outlined above. 
zkLogin~\cite{baldimtsi24zklogin}, for instance, lets users prove
that they own an account on a given service, without revealing 
sensitive fields. A zkLogin proof takes a JSON Web Token (JWT) as
secret input, establishes that the JWT is valid (for example, signed by 
the provider of the given service),
and reveals only the values of specified
fields. However, ZKPs bring tremendous costs, and require translating one's computation to a
particular formalism; more on this
below.

Another application is verifying computer-assisted mathematical proofs.
A longstanding problem in combinatorics had been: is there a way to
color all natural numbers red or blue such that every Pythagorean
triple---$(a,b,c)$ with $a^2 + b^2 = c^2$---has a red and blue member?
This problem was solved, in the negative, in 2016. The
solution is a \emph{refutation}: it establishes that a given
SAT instance is unsatisfiable. While the instance is 336~KB,
the refutation is 200~TB~\cite{heule16solving,lamb16two}.
Another result along the same lines~\cite{heule18schur}
has a 2~PB refutation (the SAT instance is
500~KB). To verify a refutation, one has to
download it and run a \emph{checker} against it; the computational costs
are 2 and 14 CPU-years, respectively~\cite{heule16solving,heule18schur}. But, if
the authors could produce a short certificate that
the checker accepted a refutation,
then people could verify for themselves that there exists a
refutation for the given SAT instance, without needing 
tens of thousands of CPU-hours.

Finally, consider Artifact Evaluation~(AE): a
committee runs an artifact produced by authors and
verifies that it behaves according to the authors' claims.
This is a laborious process. Moreover, it is infeasible for very large
workloads, necessitating scaling down artifacts.
Thus, any reduction in the overhead
of AE would be welcome.
With that in mind, we note that while for many artifacts
correctness is defined by performance, there are also cases where
an artifact's correctness is defined by whether it (re)produces
the outputs claimed by its authors.
So, what if
authors could instead supply a proof that their code indeed produces 
claimed outputs? Of course, the committee would still need to
make sure that the input, the output, and the computation itself correspond
to what is claimed in the paper, but such verification would be far
lower latency than doing those things \emph{and} re-running experiments.

\bigskip

The overall problem here is \emph{execution
integrity}. It is distinct
from program verification, which is about proving that code meets a
specification; instead, we take such code as a given, and want to
establish that the code actually ran. Execution
integrity, in various forms, has garnered intense interest from two communities:
cryptography and system security~(\S\ref{s:related}).

Cryptographers (together with complexity theorists) have 
considered execution integrity in the context of the aforementioned zero-knowledge proofs
and, more generally, probabilistic proofs~\cite{goldreich08probabilistic}. The foundations were introduced in the 1980s and
1990s~\cite{arora98proof,arora98probabilistic,goldwasser89knowledge,babai85trading,babai91checking,lund92algebraic,shamir92ip,kilian92note,micali00computationally,brassard88minimum} while the last 15 years have seen stunning
cost reductions
(see~\cite{walfish15verifying}\cite[Ch.~19]{thaler23proofs} for surveys).
However, to use this machinery,
one has to \emph{arithmetize} one's computation
(essentially, unrolling the computation, and expressing it as
add and multiply operations over a finite field), and then perform
cryptographic operations for each multiply operation.
The overhead is at least 3 orders of
magnitude, versus simply running the computation, and that's
for applications that are chosen to be amenable to arithmetization
in the first place.
Systems-style workloads, including some of the examples earlier, are out
of the question. Furthermore, arithmetizing frequently requires
manual work and is error-prone;
zkLogin, for example, had several bugs not found in off-the-shelf JWT
libraries~\cite{celi26analysis}.

Another approach to execution integrity, pursued by some systems
security researchers, is to rely on trusted hardware.
The state of the art is Confidential
Computing~\cite{confcomputingconsortium} 
based on VM-level
TEEs (Trusted Execution Environments),
in which one party can 
get assurance that a given virtual machine~(VM) ran as
intended, and did so privately. Earlier, there were 
process-level TEEs, also known as enclaves
(isolated
programs run in a protected environment), and before that, TPMs (which
enable \emph{\secureboot{}} of a known \OS image). On the one hand, the promise
of
these technologies is that, by relying on special hardware
(for example, SGX~\cite{intelsgx}, TDX~\cite{inteltdx}, SEV-SNP~\cite{amdsev},
TrustZone~\cite{trustzone}), a cloud tenant gets
certain kinds of integrity guarantees (depending on the hardware),
even if the cloud provider that hosts the infrastructure 
behaves adversarially. On the other hand, 
in cloud deployments of TEEs today,
the cloud provider does need to be
trusted to one degree or another~\cite{eisoldt2025sok,
gcpattoverview,hurst26why}~(\S\ref{s:thecase}).

For that matter, a dirty secret of the cryptographic approaches is that,
despite rhetoric about decentralization, there often is a trusted party, whether from a required setup
phase~\cite{peck16zcash, wang26trustedsetups, sui23setup} or in the overall system
architecture. For example, when using zkLogin to prove ownership of
a particular Google account, everyone has to trust Google.

\bigskip

Taking a pragmatic approach and acknowledging this fact of cloud
trust,
we ask: \emph{can we provide execution integrity
by leveraging
trust only in a cloud provider?} We want to do this in a way that
(1)~requires no changes to existing cloud interfaces, since we have no
ability to make such changes;
 (2)~proves real
programs, without much modification; and (3)~supports inputs to the
proofs that are inaccessible or secret.
Doing so is our work in this paper, which describes the design,
implementation, and experimental evaluation of \emph{\sys{}}.

In \sys, the parties -- an
untrusted prover who creates proofs that a given computation ran and
produced specific output, and a verifier who checks those proofs --
choose to trust a particular cloud provider. 
We also consider a model where a computation runs on two cloud providers, under a 1-of-2
assumption that at most
one operates
incorrectly~(\S\ref{s:discussion}).

\Sys begins from the observation that most clouds expose
vTPMs~\cite{berger06vtpm}. A vTPM is a software emulation of a
TPM~(\S\ref{s:background}), which
itself is a co-processor equipped with built-in cryptographic
primitives (for example, hashing, encryption, and signing)
and protected storage.
In principle, 
one can use a vTPM to provide \secureboot, that is, a proof
(assuming we trust the cloud) that a particular
VM ran on a particular cloud provider. 
In practice, though,
opaque firmware and boot-process non-determinism complicate the process
of linking a proof to a
particular VM~\cite{eisoldt2025sok, hurst26why}.

Crucially, however, \secureboot{} -- even in its idealized form --
is insufficient to prove that a specific computation ran. One also needs
a mechanism that connects booting the VM to 
running a specific function.
One could imagine hard-coding a VM
to run only a specific binary. But in that sort of setup,
creating proofs would be painful because the prover would have to
periodically stop working, reboot their system, and create the proof
from an untouched system.

Instead, we want to let the prover 
create proofs, possibly repeatedly, in an environment that resembles a
normal system. The challenge is that the environment cannot truly be a normal
system, because then the prover, who has root privileges,
could subvert the proving machinery. 
\Sys aims for the following compromise. Except when a computation is
being proved, the prover has normal use of its VM.
But to ensure that a proof of execution means what it seems to,
a proved computation is limited to a specific namespace,
cannot be ptraced, cannot share writeable memory, and must take input and deliver output
through controlled channels.

\Sys composes several techniques~(\S\ref{s:design}--\S\ref{s:impl}).
First, \sys introduces a technique by which a verifier can get assurance
that a VM with a specific kernel actually booted
in a cloud environment, without the verifier needing to interact with the running
instance.
Second, \sys uses a vTPM
to connect
this assurance to a proof that a particular computation ran in the same
VM.
Third, \sys creates an execution environment that seals in public inputs
but allows for secret inputs, by constructing
a \emph{merged} file system.
Finally, \sys uses existing kernel protection mechanisms for a new purpose, namely
preventing the prover from 
interfering with certain trusted components, including the attestation
mechanism.

Experiments~(\S\ref{s:eval}) with our implementation of \sys demonstrate
that \sys proofs are constant-sized, verification scales only with the
size of the input and output (as we would wish), and proving time is
only single-digit percentages above an unproved execution. Moreover,
\sys is orders of magnitude cheaper for the prover than ZKPs, and has
lower prover overhead than a baseline design based on TEEs.

We readily admit that building \sys did not involve a galaxy-brain hack.
While it is tricky to get the details right, we are not claiming
that the individual techniques in \sys are of independent interest; many
are built on known mechanisms. Instead, \sys represents a new use of
those mechanisms: \sys's contribution is in creating a novel
synthesis in response to a new formulation of execution integrity.

 \section{Setup and background}

\subsection{Problem statement, (non)goals, and threat model}
\label{s:problemstatement}
\label{s:designgoals}

A \emph{prover}, who faces skeptical \emph{verifiers}, wishes to prove
that it (the prover) used a well-known execution substrate (for example,
a designated cloud platform $c$; we will refer to such substrates as
\emph{clouds} or \emph{cloud platforms}) to run a given program $f$ on a
given input \pubinput, and that doing so produced output \puboutput. The
form of the proof should be a \emph{certificate}, namely a short blob of
bytes, which we sometimes refer to as a \emph{proof}. The same
certificate should work for any verifier, and a verifier should be able
to check this certificate long after the execution terminates; borrowing
terms from the cryptography literature, we refer to the combination of
these properties as \emph{publicly verifiable} and
\emph{non-interactive}.

The program $f$ is allowed to take
\emph{hidden} input that is not part of \pubinput; hidden input means
inaccessible to verifiers, or even
\emph{secret}, meaning that a verifier should not be able to extract
it from the certificate. If the prover indeed did as claimed (ran $f$ on $c$ on
input \pubinput to produce output \puboutput) then a skeptical verifier should be
persuaded. Conversely, if it did not do so,
the verifier should reject
the proof.

This setup should meet the following goals:

\begin{newitemize}

\item \emph{Support systems-scale workloads.}
By this we mean programs that (a)~use modern libraries on commodity servers,
and (b)~require such a server to compute for at least ten minutes.
This lower bound is somewhat arbitrary but does rule out 
general-purpose ZKPs.

\item \emph{Compatible.} This means no changes should be required to the
cloud platform, since we have no power to effect change in
the interfaces exposed by cloud providers. Modifications to the 
program $f$ are acceptable but should be kept small. This avoids errors
from translation~(\S\ref{s:intro}) and enhances convenience. 

\item \emph{Verification should be efficient.} This means
verification would ideally require fewer resources than the original
computation, consistent with some of the examples in the introduction.
 In any case, the only linear scaling in the verifier's costs should
be in the size of \pubinput and \puboutput (which is unavoidable because 
the verifier has to handle them).

\item \emph{Proving should be computationally inexpensive.} Creating a
proof should not burden the prover. For the sake of
specificity, we require that a proved execution costs less than 110\% of
the cost of executing $f$ without any proof. 

\item \emph{Proving should be convenient.} The prover should be able to
use a system (a virtual machine) as it is, and prove executions without
paying for virtual machine startup.
In
particular, we want to allow a prover to repeatedly \emph{interact} with the
environment producing the proofs, because the alternative is highly
inconvenient.

\end{newitemize}

\noindent In addition, the following are non-goals:

\begin{newitemize}

\item \emph{Program correctness.} We will not consider
whether $f$ meets some higher-level
specification. Establishing such a correspondence is the domain of 
program verification, which is complementary. Our concern is showing
that the given program, buggy or otherwise, actually ran.

\item \emph{Removing trust from clouds.} As we argued in the
introduction and will return to below, today's approaches to execution
integrity \emph{do} trust clouds, despite the best of intentions in
lowering the size of the trusted computing 
base~(\S\ref{s:thecase}).
Rather than design as if that is not the case, we acknowledge this reality
(though we consider lowering trust with replication;
\S\ref{s:disc}). 

\item \emph{Availability.} An obstructionist prover can always decline to
produce proofs or execute anything at all.

\end{newitemize} 

\paragraph{Threat model.}
\label{s:threatmodel}

Any system meeting the above goals should defend against an adversarial
prover (who wants to forge false proofs) and an adversarial verifier
(who wants to learn secret inputs). Neither the prover nor the verifier
has physical access to the cloud platform. All parties trust a guest \OS
running in the cloud. We assume that the prover cannot compromise this
\OS. However, the prover is given complete control of
user-space.
All parties are subject to standard cryptographic
assumptions.

\subsection{Background}
\label{s:background}

A TPM is a standardized~\cite{tpm2.0} tamper-resistant cryptographic
co-processor implementing cryptographic primitives including random
number generation, signing, and hashing. A TPM contains a unique,
non-volatile \emph{endorsement key}, which is placed in the TPM by
the manufacturer.
A TPM also contains a small number of \emph{Platform
Configuration Registers (PCRs)} that can be modified.
We present a simplified API:
\begin{newitemize}

\item \createkey: Creates a public key pair, called an \emph{attestation
key} pair, and stores it in the TPM.

\item \extend{pcr}{digest}: Updates the contents of the specified PCR by
concatenating the current contents with the provided digest and hashing
the result to produce a new \mbox{SHA-256} digest.

\item \tpmquote{key\_id}{pcr\_list}: Signs the
contents of the specified PCRs using the private attestation key
identified by key id. The result of this operation is called a
\emph{quote}.

\item \reset{pcr}: Resets the specified PCR to its initial value. This
works only on some PCRs, called \emph{resettable}. 

\item \certify{key\_id}: Confirms that a given key is associated with a
specific TPM, by producing a signature over the public attestation key
using its manufacturer-provided endorsement key.
The resulting signature lives in a certificate.

\end{newitemize}

In principle, an \emph{\secureboot{}}
primitive (sometimes called \emph{measured boot}) gives assurance that a particular software stack
is running on the machine containing the TPM.
This is done
by \extendnoargs{}ing boot-related information into non-resettable PCRs and
then \tpmquotenoargs{}ing over those PCRs. 
The quote is accompanied by a certificate produced by \certify{}.
To validate, a party does the following:
(a)~verifies that the public attestation key is signed by the TPM's manufacturer key,
(b)~verifies that the quote is signed by the public attestation key, and
(c)~verifies that the contents of the quote match the expected values
for the software stack (which is easier said than done;
\S\ref{s:thecase}, \S\ref{s:securebootimpl}).

Although TPMs were originally envisioned as hardware, one can implement
the identical interface in software.
This is called a \emph{virtual TPM}, or
\emph{vTPM}~\cite{berger06vtpm},
and is a typical feature on cloud
servers~\cite{vmwarevtpm, gcpvtpm, awsvtpm, azurevtpm}.
A vTPM has an
endorsement key supplied by the cloud itself.
These vTPMs are available to cloud tenants who can use a form of
\secureboot where trust is rooted in the cloud provider.
Of course, cloud providers assert, and we must all trust, that the vTPM actually keeps secrets safe and produces
correct quotes.

\subsection{Do TEEs solve execution integrity?}
\label{s:thecase}

As mentioned in the introduction, TEEs have received an enormous amount
of attention~(\S\ref{s:related}).
The primary motivation
for TEEs has not been integrity. It has been \emph{confidentiality};
indeed, the modern effort is called Confidential Computing. A
common example is allowing a user to run LLM inference on the cloud
without the cloud having access to the prompt, and perhaps without the
user getting access to the model.

To that end, modern TEEs construct an isolated execution environment in
which code and data inside the TEE (typically an entire VM) are
unreadable by hardware and software outside the TEE. Modern TEEs also
provide an integrity guarantee, namely that even if a hypervisor (as
would be operated by a cloud) is malicious, one can establish,
by building on
attestation, that a particular virtual machine
is running without
interference from the hypervisor.
Both confidentiality and integrity are enabled by specialized
hardware, for example, Intel TDX or AMD SEV-SNP~\cite{inteltdx, amdsev}, and
the root of trust is the hardware manufacturer.

From this description and general intuition about TEEs, two natural
assumptions are:
(a)~TEEs avoid the need to trust clouds, and
(b)~attestation straightforwardly
allows TEEs to prove
execution of functions under our design goals. Yet, neither holds.
Starting with the first assumption, although TEEs in principle give
guarantees to the layers above the hypervisor,
in practice cloud providers control firmware or other privileged software
in the guest, and do not publish it.  This setup 
places the cloud provider squarely inside the trusted computing
base~\cite{eisoldt2025sok,gcpattoverview,hurst26why}.
Quoting Eisoldt et al.~\cite{eisoldt2025sok}, there is ``a
fundamental mismatch between the theoretical guarantees of confidential
computing and the practical reality of how it is
implemented''.

Trust in the cloud can be reduced; for example, well-resourced organizations
maintain a registry of known-good digests~\cite{hurst26why}, allowing
them to detect if a stack boots inconsistently. However, this sort of
thing is beyond the capabilities of ordinary cloud tenants. More
fundamentally, since such registries are, for now, maintained
individually by each organization that needs one, there is no way to
prove to someone outside the organization that a given stack booted the
way that it was supposed to---unless both parties trust the cloud.

This brings us to the second assumption above. Even if the TEE
completely removed trust in clouds and even if it enabled
publicly-verifiable certificates~(\S\ref{s:problemstatement})
that a given software stack booted, the challenge mentioned in the
introduction remains. Namely, 
a prover who is using the proving platform
interactively~(\S\ref{s:problemstatement}) would need additional machinery
to convince a skeptical
verifier that it ran a particular program atop the booted software
stack.

We have not focused on the common critique that TEEs have been plagued by
attacks~\cite{munoz23survey, chuang26teefail, zhang26stackwarp,
meulemeester26batteringram, seto25wiretap}, because 
cloud use of TEEs eliminates physical access by users.

One could imagine a future where cloud platforms provide TEEs
in the ideal form.
However, any system for execution integrity
would still need a mechanism for producing execution proofs
(potentially by leveraging attestation)
and a way to prevent provers from subverting that
mechanism.
This, at a high level, is what
\sys has to do anyway.

 \begin{figure}[t]
\centering
{
\footnotesize
\begin{tikzpicture}
    \tikzset{>={Triangle}}
\node[draw, thick, rectangle, minimum width=6.4cm, minimum height=4.4cm, align=center] (cloudvm) {};
    \node[anchor=north] at (cloudvm.north) {Cloud VM};
\node[draw, thick, rectangle, minimum width=2cm, minimum height=0.5cm, align=center, below=0.5cm of cloudvm] (provider) {Cloud provider};
    \node[draw, thick, rectangle, minimum width=2cm, minimum height=0.5cm, align=center, left=2cm of provider] (verifier) {Verifier};
\node[draw, thick, rectangle, minimum width=6cm, minimum height=0.5cm, align=center, above=0.2cm of cloudvm.south] (firmware) {Cloud firmware};
    \node[draw, thick, rectangle, minimum width=6cm, minimum height=0.5cm, align=center, above=0.2cm of firmware.north] (kernel) {\syskernel};
    \node[draw, thick, rectangle, minimum width=2.5cm, minimum height=0.5cm, align=center, above right=1.7cm and 0.4cm of kernel.north] (util) {\sysutility};
    \node[draw, thick, rectangle, minimum width=2.5cm, minimum height=0.5cm, align=center, above left=1.7cm and 0.4cm of kernel.north] (prover) {Prover};
\node[draw, thick, rectangle, minimum width=1.6cm, minimum height=0.5cm, align=center, above=0.6cm of kernel.north, xshift=0.2cm] (task) {Task};
    \node[draw, thick, dashed, rectangle, minimum width=1.6cm, minimum height=0.5cm, align=center, left=0.6cm of task] (hidden) {Hidden input};
\node[draw, thick, rectangle, minimum width=1.6cm, minimum height=0.5cm, align=center, below=3.65cm of util, xshift=0.3cm] (vtpm) {vTPM};
\node[anchor=center] (empty) at ($(prover.center -| verifier.center)$) {};
\draw[->, thick] (provider) -- (cloudvm) node[midway, right] {\circlednum{1}};
\draw[<->, thick] ($(vtpm.north)+(-0.55cm,0)$) -- ($(firmware.south -| vtpm.north)+(-0.55cm,0)$) node[pos=0.4, left] {\circlednum{2}};
    \draw[->, thick] ($(prover.east)+(0,0.1cm)$) -- ($(util.west)+(0,0.1cm)$) node[midway, above] {\circlednum{3}};
    \draw[->, thick] ($(util.south)+(0.45cm,0)$) -- ($(kernel.north -| util.south)+(0.45cm,0)$) node[midway, left] {\circlednum{3}};
    \draw[<->, thick] (kernel.north -| task.south) -- (task.south) node[midway, right] {\circlednum{4}};
    \draw[<->, thick] (task) -- (hidden);
\draw[<-, thick] ($(util.south -| vtpm.north)+(0.55cm,0)$) -- ($(kernel.north -| vtpm.north)+(0.55cm,0)$) node[midway, right] {\circlednum{5}};
    \draw[thick] ($(kernel.south -| vtpm.north)+(0.55cm,0)$) -- ($(firmware.north -| vtpm.north)+(0.55cm,0)$);
    \draw[->, thick] ($(firmware.south -| vtpm.north)+(0.55cm,0)$) -- ($(vtpm.north)+(0.55cm,0)$);
\draw[<-, thick] (kernel.south -| vtpm.north) -- (firmware.north -| vtpm.north);
    \draw[->, thick] (firmware.south -| vtpm.north) -- (vtpm.north) node[pos=0.6, right, inner sep=1pt] {\circlednum{4}};
    \draw[->, thick] ($(util.west)-(0,0.1cm)$) -- ($(prover.east)-(0,0.1cm)$) node[midway, below] {\circlednum{6}};
    \draw[->, thick] (prover) -- (empty) node[midway, above] {\circlednum{7}};
    \draw[<-, thick] (verifier) -- (empty) node[midway, left] {\circlednum{8}};
    \draw[<->, thick] (verifier) -- (provider) node[midway, above] {\circlednum{9}};
\end{tikzpicture}
}
\caption{
Overview of \sys.
\circlednum{1}~The cloud boots a VM with \secureboot enabled.
This VM loads the \syskernel.
\circlednum{2}~The vTPM produces a quote of the full boot process
(including the \syskernel).
\circlednum{3}~From time to time, the prover, who has full access to the VM,
uses the \sysutility to submit a task for proving.
\circlednum{4}~In response, the
\syskernel prepares and
launches the task, which possibly uses 
hidden~(\S\ref{s:problemstatement}) input.
\circlednum{5}~When the task completes, the \sysutility requests a quote from the
vTPM over the task and its output.
\circlednum{6}~The \sysutility returns this quote to the prover. 
\circlednum{7}~Combined, the \secureboot quote and the task
quote are the full proof of execution integrity; the prover publishes
them.
\circlednum{8}~A verifier fetches the proof (no prover interaction is required).
\circlednum{9}~The verifier checks the proof using the cloud's public key.
}
\label{f:system}
\end{figure}

 \begin{figure}[ht]
\centering
\small
\fbox{\begin{minipage}{3.2in}
\procedurev{ProveVM() $\rightarrow (\certakey, \attestationkey, \quotekernel)$}
(\circlednum{1}, \circlednum{2} in Fig.~\ref{f:system})
\begin{algoenum}
\item Boot the \syskernel in the cloud
\item Get the vTPM's attestation key \attestationkey
\item Get a quote \quotekernel over non-resettable PCRs, verifiable by \attestationkey
\item Get a certificate chain \certakey certifying that \attestationkey is a valid
  attestation key, verifiable by the cloud's public key \cloudpk
\item Return \certakey, \attestationkey, and \quotekernel
\end{algoenum}

\procedurev{RequestProof($f$, \pubinput)}
(\circlednum{3} in Fig.~\ref{f:system})
\begin{algoenum}
\item Copy $f$, $f$'s dependencies, and $\pubinput$ to
make an image, \fsimage \item Submit the task in \fsimage to the 
\syskernel
\end{algoenum}

\procedurev{ProveTask() $\rightarrow (\puboutput, \thequote)$}
(\circlednum{4}, \circlednum{5}, \circlednum{6} in Fig.~\ref{f:system})
\begin{algoenum}
\item Prepare an isolated namespace, \namespace
\item Fetch the task $(f,\pubinput)$ in \fsimage and execute 
it in \namespace to produce $\puboutput$
\item Extend hashes of \fsimage, $f$, \pubinput, and \puboutput
into the vTPM, and get a 
quote of them and the boot measurements: \thequote
\item Return \puboutput and \thequote
\end{algoenum}

\procedurev{VerifyVM($\certakey, \attestationkey, \quotekernel$)}
(\circlednum{9} in Fig.~\ref{f:system})
\begin{algoenum}
\item \label{f:protocol:verifyvm:1} Replay the boot process of the \syskernel to check that \quotekernel matches
what is expected
\item Use \cloudpk to verify \certakey
\item \label{f:protocol:verifyvm:3} Use \attestationkey to verify \quotekernel
\end{algoenum}

\procedurev{VerifyTaskProof(\fsimage, $f$, \pubinput, \puboutput, \thequote)}
(\circlednum{9} in Fig.~\ref{f:system})
\begin{algoenum}
\item \label{it:vtp:recompute} Check that \fsimage, $f$, \pubinput,
and \puboutput are consistent with \thequote
\item Check that \thequote and \quotekernel agree on non-resettable PCRs
\item \label{f:protocol:verifytaskproof:2} Use \attestationkey to verify \thequote
\end{algoenum}\vspace{-5pt}

\end{minipage}}
\caption{The core proving and verifying protocol in \sys.}
\label{f:protocol}
\end{figure}

\section{Design of \sys}
\label{s:design}

Figure~\ref{f:system} depicts the design of \sys and the high-level
protocol steps. There is a well-known cloud public key \cloudpk and a
well-known kernel modified to work with \sys; we call this the
\emph{\syskernel{}}. The \syskernel is accompanied by a user-space utility,
called the \emph{\sysutility{}},
that allows a prover to submit \emph{tasks} and retrieve \emph{proofs}.

Figure~\ref{f:protocol} details tasks and proofs.  A task is a request
to execute program $f$ with input \pubinput
(a file or collection of files).
The distinction between $f$ and
\pubinput is mostly for expository convenience. Indeed, in
\mbox{RequestProof}~(Fig.~\ref{f:protocol}),
the \sysutility
copies $f$ and \pubinput
into a file system image, \fsimage,
and 
then \mbox{ProveTask} handles \fsimage as a whole.
Note that $f$ could
thus be a statically-linked binary, a dynamically-linked binary (if the
shared libraries and their versions are inside \fsimage), 
or a script (if the interpreter and its dependencies are inside 
\fsimage).

A proof is in two parts, with trust rooted in the cloud's
public key, \cloudpk. The first is a quote that measures the \syskernel;
the \sysutility
has to collect this part once per VM (\mbox{ProveVM} in Fig.~\ref{f:protocol}).
The second part, which is per-task,
is a quote over the file system image $\fsimage$,
the program $f$ selected for execution,
its public input $\pubinput$, and the resulting output $\puboutput$.
These quotes are linked by being verifiable using the same attestation key,
\attestationkey (in \mbox{VerifyVM} and \mbox{VerifyTaskProof},
Fig.~\ref{f:protocol}), which is \emph{certified}~(\S\ref{s:background}) by the cloud
provider's public key.
A full proof is the following 4-tuple:
(\certakey, \attestationkey, \quotekernel, \thequote).
We refer to the first 3 components as the \emph{per-VM piece}
and the last as the \emph{per-task piece}.

The per-VM piece requires the verifier to boot the
\syskernel itself in the cloud.
This is required to verify the per-VM quote, \quotekernel,
and only needs to be done
once per cloud
provider (details in~\S\ref{s:securebootimpl}).

The \syskernel must prevent the prover from maliciously interfering with running
tasks, modifying anything else that is quoted, or interacting with the
vTPM outside of the dedicated interface.
The \syskernel must also ensure that any quote refers to what it
seems to, specifically that $f$ itself was executed, that the input was
indeed \pubinput, and that the output was indeed \puboutput.
Section~\ref{s:pertaskimpl} gives details.

The task's isolation, however, is not absolute.
To handle hidden inputs~(\S\ref{s:problemstatement}), \sys deliberately
allows $f$ to ingest auxiliary input through 
channels not captured by any quotes, including
network interactions, IPC
interactions, and file accesses that resolve
outside the namespace \namespace~(Fig.~\ref{f:protocol}).
To illustrate, consider the computer-assisted proof
examples~(\S\ref{s:intro}).
There, $f$ is the checker and \pubinput is the SAT instance. The actual refutation that
establishes the unsatisfiability of \pubinput could live on a local file system
or across the network; the verifier is assured that $f$ did read in a
valid refutation.

Support for limited prover interference is a mixed blessing.
It allows for hidden inputs, but it also means that $f$ must handle
all possible maliciously crafted auxiliary inputs, network and IPC data,
and signals and syscall failures.
Additionally, for the proof to be meaningful, the behavior of $f$ 
    must be well-defined, which implies that
all libraries used by, and dependencies of, $f$ are contained
within \fsimage, and possibly within $f$ itself.
We call this property \emph{\dependencycomplete{}}.
Meanwhile, for the verifier, a precondition to accepting a proof that involves $f$
    is checking that $f$ and \fsimage are \dependencycomplete.
While enumerating a full list of dependencies
for arbitrary programs is undecidable, 
in practice, frameworks like SLSA~\cite{slsa}, 
and tools like \texttt{ldd} and Nix~\cite{dolstra2004nix}
can help with this process.

 \section{Implementation of \sys}
\label{s:impl}

The \syskernel is a \numLocPatch-line patch to Linux 6.8.
The patch exposes a read-write device called
\sysinterfacelong; we often abbreviate to \sysinterface.
The \sysutility comprises a \numLocProverBash-line bash script and a 
\numLocProverGo-line Go program.
It 
exposes an interface for packing a task into a file system image,
proving a task, and 
fetching a quote. It also reads and writes to \sysinterface and invokes user-level TPM libraries~\cite{tpm2tools, gotpmtools}.
The \syskernel is run with a \sys-specific LSM~\cite{lsm,wright02linux}
configuration, passed in to the kernel's command line.
\sys's verifier is implemented in \numLocVerifier\xspace lines of bash
and invokes basic cryptographic utilities.

The rest of this section unpacks protocol details that were abstracted
earlier. We also describe how \sys provides an isolated
execution environment for tasks, despite a possibly-meddling prover.

\begin{figure}[t]
\centering
\small
\fbox{\begin{minipage}{3.2in}
\procedurev{ProveTaskImpl(\fsimagedisk, \entrypoint, args) $\rightarrow$ (\puboutput, \thequote)}
\begin{algoenum}
\item (\fsimageram, \thethread) $\gets$ PrepareTask(\fsimagedisk) // See Figure~\ref{f:preptaskimpl}
\item \label{it:execute} \puboutput $\gets$ ExecuteTask(\thethread, \entrypoint, args) 
\item \thequote $\gets$ QuoteTask(\fsimageram, \entrypoint, args, \puboutput)
\item Return \puboutput and \thequote  
\end{algoenum}

\procedurev{QuoteTask(\fsimageram, \entrypoint, args, \puboutput) $\rightarrow Q$}
\begin{algoenum}
\item \label{f:provetaskimpl:quotetask:1} \reset{\pcrtwentythree{}}
\item \extend{\pcrtwentythree{}}{Hash(\fsimageram)}
\item \extend{\pcrtwentythree{}}{Hash(\entrypoint)}
\item \extend{\pcrtwentythree{}}{Hash(args)}
\item \label{f:provetaskimpl:quotetask:5} \extend{\pcrtwentythree{}}{Hash(\puboutput)}
\item $Q \gets$ \tpmquote{\attestationkey}{[non-resettable PCRs and \pcrtwentythree{}]}
\item Return $Q$ 
\end{algoenum}\vspace{-5pt}

\end{minipage}}
\caption{Implementation details of ProveTask(). This functionality is
implemented in the \syskernel, except that \tpmquotenoargs{} is invoked
by the \sysutility.}
\label{f:provetaskimpl}
\end{figure}

\subsection{Boot: proving and verifying}
\label{s:securebootimpl}
The sequence corresponding to ProveVM in Figure~\ref{f:protocol} differs
among clouds. We describe a representative sequence,
assuming
the following stack: Google Cloud Platform (GCP) firmware,
Shim (EFI bootloader),
GRUB (full bootloader),
Linux kernel, \verb+initrd+ (initial RAM disk), and command line.

To begin, the GCP firmware initializes the vTPM, hashes its
own metadata (version and platform), and then \extendnoargs{}s the resulting digest into
PCRs~(\S\ref{s:background}) in the vTPM.

Then, earlier phases in the boot sequence hash subsequent components into the vTPM.
Specifically, the firmware loads Shim,
hashes it, \extendnoargs{}s the resulting digest into PCRs
in the vTPM, and then transfers control to Shim.
Shim repeats this process for GRUB, which repeats it for the kernel,
\verb+initrd+, and command line, before transferring control to the kernel.

Throughout booting, the various components not only maintain digests but also
contribute to a full append-only \emph{event log}
that can be replayed to reconstruct the
final state of the PCRs.
After boot, these PCRs are non-resettable.

The \sysutility then calls \createkeynoparens~(\S\ref{s:background}) to 
generate an attestation key \attestationkey (Fig.~\ref{f:protocol}), 
\tpmquotenoargs{} with this attestation key on the PCRs involved in the boot 
sequence to get \quotekernel, and \certifynoargs~(\S\ref{s:background}) to 
get \certakey.

The verifier must boot the kernel that the prover
allegedly booted and check for consistency with \quotekernel
(VerifyVM, Fig.~\ref{f:protocol}). A challenge is that the
event log and boot bundle (firmware, bootloaders, and so
on), which are covered by \quotekernel, cannot
be derived from the kernel alone. Moreover, the event log and boot bundle can vary
across VMs, even on the same cloud.

However, we observe that, in practice, (1)~the \emph{only} sources of variation
are firmware updates or differences in the event log that reflect
different machine configurations (for example, number of vCPUs or amount
of RAM),\footnote{We observed this empirically. Also, there is a good
reason for it: providers want to support \emph{secure} boot~\cite{uefi22secureboot},
wherein components
earlier in the boot sequence both hash \emph{and} verify the digests of
later components. This implies that the event log needs to be somewhat
stable.}
(2)~the digests of the firmware and instance type are covered by \quotekernel
itself, and (3)~these digests are inserted into \quotekernel by the
cloud provider and thus under our trust model do not need to be checked or
verified against known-good values.

\Sys's verifier exploits these facts as follows. It boots the kernel,
thereby collecting an event log; blanks out the entries that correspond
to firmware or are dependent on the instance type; fills these entries with
values provided with \quotekernel (from the prover but ultimately the
cloud provider); \emph{replays} the modified event log; hashes
to get an expected digest; and checks that \quotekernel is a signature
over the expected digest.

\begin{figure}[t]
\centering
\small
\fbox{\begin{minipage}{3.2in}
\procedurev{PrepareTask(\fsimagedisk) $\rightarrow$ (\fsimageram, \thethread)} 
\begin{algoenum}
    \item \label{f:preptaskimpl:1} Copy \fsimagedisk into RAM; call the resulting file system \fsimageram.
    \item \label{f:preptaskimpl:2} Enforce immutability of the (in-memory) inode for \fsimageram
via LSM hooks 
  \item Spawn a kernel thread \thethread
\item Create a new private mount namespace for \thethread
\item Mount \fsimageram in this namespace at \mnttask
\item Mount an OverlayFS at \texttt{/mnt/merged}, combining \mnttask with the host root \texttt{/}
\item Set \texttt{/mnt/merged} as the root filesystem for \thethread
  \item Return \fsimageram and \thethread 
\end{algoenum}\vspace{-5pt}
\end{minipage}}
\caption{Preparing a task for proving.}
\label{f:preptaskimpl}
\end{figure}
 
\subsection{Per-task proving and verifying}
\label{s:pertaskimpl}
Figure~\ref{f:provetaskimpl} depicts \mbox{ProveTaskImpl}, which
implements the functionality in
ProveTask~(Fig.~\ref{f:protocol}). 
\mbox{ProveTaskImpl} is invoked when
the \sysutility writes to \sysinterface.
The input to ProveTaskImpl is a path to the file system image 
that the prover supplied to 
RequestProof,
a relative \entrypoint (inside that
image)
to the program to run,
and arguments for that program. ProveTaskImpl prepares an execution
environment, including a specially configured namespace,
executes the
task, and collects the output. Finally, ProveTaskImpl quotes; it does so by
resetting and extending into \pcrtwentythree{}, which is a mutable and resettable
PCR~(\S\ref{s:background}) that \sys
monopolizes.
The verifier,
of course, checks the quote (VerifyTaskProof,
Fig.~\ref{f:protocol}).

The ambient challenge here is that the prover has root access,
interacting with the VM like a normal system. As a consequence, \sys has
to ensure not only that a task executes in an isolated way (so that a
proof means what it seems to) but also that a malicious prover cannot corrupt 
the kernel, the execution of the task,
or the attestation mechanism.
The rest of the section describes how to prepare such an isolated
environment, while Section~\ref{s:security} describes how \sys 
prevents a 
malicious prover from forging a valid full proof.

\paragraph{Per-task preparation.} Figure~\ref{f:preptaskimpl} depicts
the steps to prepare an execution environment. The \syskernel
creates \fsimageram
as an immutable version of \fsimagedisk in RAM,
not backed by a writable block device.
Without a backing device, all modifications to \fsimageram occur via the file system interface.
Immutability is enforced by the \syskernel, 
by registering for LSM hooks in file-related 
system calls, and applying \sys-specific access control.
Additionally, \sys uses
seal flags~\cite{fgetseals} on the inode for \fsimageram, which
disallows modifications to that inode.

This technique
ensures that the desired program will execute from the stated input
\pubinput, because \pubinput is sealed into \fsimageram.
(Why not simply
make \fsimageram read-only in a conventional way? 
Because \sys must provide protection
even against a privileged user,
who could easily circumvent conventional read-only mounts.)

\begin{figure}[t]
\centering
{\footnotesize
\begin{tikzpicture}
\tikzset{>={Triangle}}

\def\filewidth{2.2cm}
\def\fileheight{0.4cm}

\node[draw, thick, rectangle, minimum width=0.6cm, minimum height=4.8cm, align=center] (userspace) {};
\node[anchor=north] at (userspace.north) {\thethread};

\node[draw, thick, rectangle, minimum width=6.7cm, minimum height=4.8cm, align=center, right=0.8cm of userspace] (overlay) {};
\node[anchor=north] at (overlay.north) {OverlayFS (\texttt{/mnt/merged})};

\node[draw, thick, rectangle, minimum width=2.4cm, minimum height=4cm, align=center, below right=-1.7cm and 0.1cm of overlay.west] (topfs) {};
\node[anchor=north] at (topfs.north) {\mnttask};
\node[draw, thick, rectangle, minimum width=2.4cm, minimum height=4cm, align=center, right=0.1cm of topfs.east] (botfs) {};
\node[anchor=north] at (botfs.north) {\texttt{/}};

\node[draw, thick, rectangle, minimum width=\filewidth, minimum height=\fileheight, align=center, below=0.5cm of topfs.north] (a) {\texttt{a.out}};

\node[draw, thick, rectangle, minimum width=\filewidth, minimum height=\fileheight, align=center, below=1.0cm of topfs.north] (c1) {\texttt{libc.so}};
\node[draw, thick, dashed, rectangle, minimum width=\filewidth, minimum height=\fileheight, align=center, below=1.0cm of botfs.north] (c2) {\texttt{libc.so}};

\node[draw, thick, rectangle, minimum width=\filewidth, minimum height=\fileheight, align=center, below=1.5cm of topfs.north] (v1) {\texttt{linux-vdso.so}};
\node[draw, thick, dashed, rectangle, minimum width=\filewidth, minimum height=\fileheight, align=center, below=1.5cm of botfs.north] (v2) {\texttt{linux-vdso.so}};

\node[draw, thick, rectangle, minimum width=\filewidth, minimum height=\fileheight, align=center, below=2cm of topfs.north] (l1) {\texttt{ld-linux.so}};
\node[draw, thick, dashed, rectangle, minimum width=\filewidth, minimum height=\fileheight, align=center, below=2cm of botfs.north] (l2) {\texttt{ld-linux.so}};

\node[draw, thick, rectangle, minimum width=\filewidth, minimum height=\fileheight, align=center, below=2.7cm of topfs.north] (cnf) {\texttt{formula.cnf}};

\node[draw, thick, rectangle, minimum width=\filewidth, minimum height=\fileheight, align=center, below=3.4cm of botfs.north] (drat) {\texttt{unsat.drat}};

\draw[dotted, thick] ($(overlay.west|-a.north)+(0,0.1cm)$) -- ($(overlay.east|-a.north)+(0,0.1cm)$);
\draw[dotted, thick] ($(overlay.west|-cnf.north)+(0,0.13cm)$) -- ($(overlay.east|-cnf.north)+(0,0.13cm)$);
\draw[dotted, thick] ($(overlay.west|-drat.north)+(0,0.13cm)$) -- ($(overlay.east|-drat.north)+(0,0.13cm)$);
\draw[dotted, thick] ($(overlay.west|-drat.south)-(0,0.1cm)$) -- ($(overlay.east|-drat.south)-(0,0.1cm)$);

\node[anchor=center] at ($(overlay.east|-v2)-(0.85cm,-0.1cm)$) {\textit{Program}};
\node[anchor=center] at ($(overlay.east|-cnf)-(0.85cm,0)$) {\textit{Input}};
\node[anchor=center, text width=2cm, align=center] at ($(overlay.east|-drat)-(0.85cm,0)$) {\textit{Hidden\\input}};

\draw[<-, thick] ($(userspace.east|-a.west)$) -- ($(a.west)$) node[pos=0.4, above] {};
\draw[<-, thick] ($(userspace.east|-c1.west)$) -- ($(c1.west)$) node[pos=0.4, above] {};
\draw[<-, thick] ($(userspace.east|-v1.west)$) -- ($(v1.west)$) node[pos=0.4, above] {};
\draw[<-, thick] ($(userspace.east|-l1.west)$) -- ($(l1.west)$) node[pos=0.4, above] {};
\draw[<-, thick] ($(userspace.east|-cnf.west)$) -- ($(cnf.west)$) node[pos=0.4, above] {};
\draw[<-, thick] ($(userspace.east|-drat.west)$) -- ($(drat.west)$) node[pos=0.4, above] {};
\end{tikzpicture}
}
\caption{Example merged file system used in \sys for 
refutation proofs~(\S\ref{s:intro}, \S\ref{s:eval}). This layout is
real though the file names are shortened.
The approach relies on OverlayFS~\cite{overlayfs}.
 \thethread 
sees a merged view of
the file system \mnttask (which holds the immutable \fsimageram)
and the host file system \texttt{/}.
If a path resolves to a file in \mnttask,
then \thethread reads that
version of the file. Otherwise, it reads the file from
\texttt{/}.
The full overlay file system is read-only: \thethread cannot modify any files
in \mnttask or \texttt{/}.}
\label{f:overlay}
\end{figure}
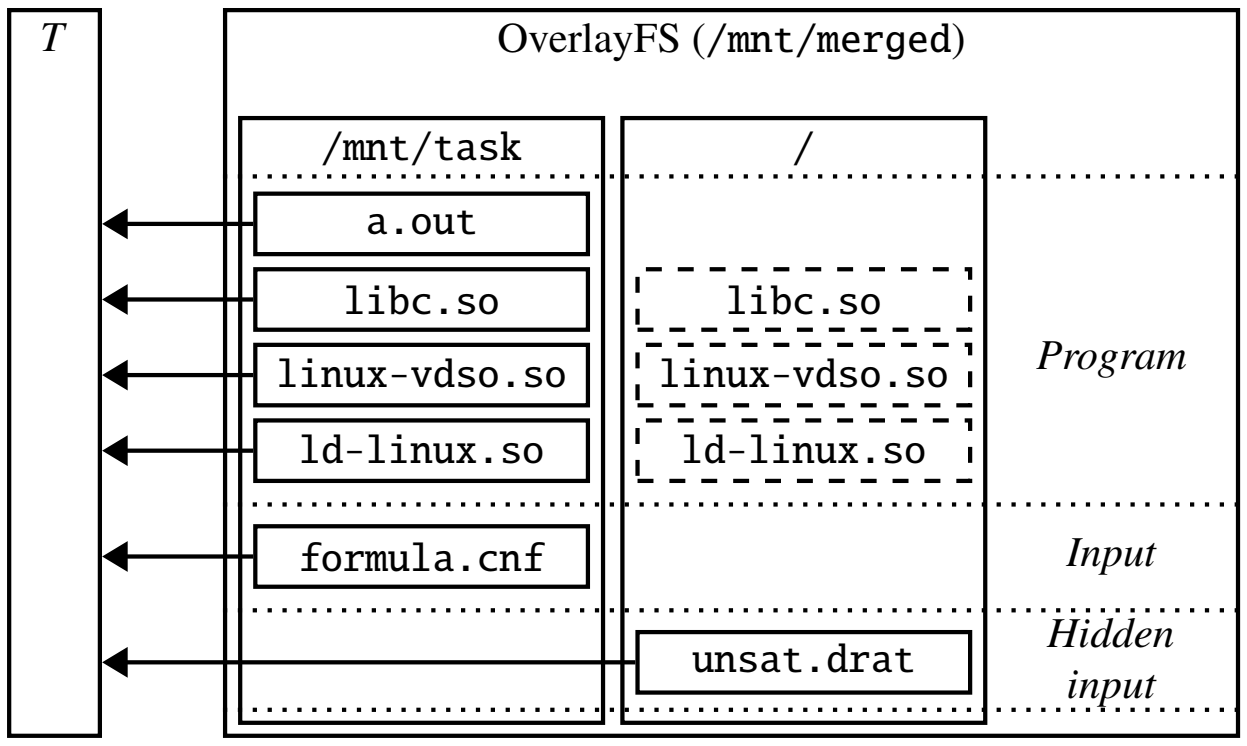

However, \fsimageram on its own is insufficient. Recall
that \sys must support hidden inputs~(\S\ref{s:problemstatement}) that
are expressly not part of \fsimageram. 
\Sys solves this problem by
presenting a \emph{merged} read-only file system to the executing
task.
This
merged file system
combines \fsimageram with the ordinary file system on the VM.
Figure~\ref{f:overlay} depicts the approach; it relies on
OverlayFS~\cite{overlayfs}. 
The overall configuration 
is frozen by registering LSM hooks in mount-related 
syscalls.

\paragraph{Per-task execution.}
The \syskernel creates a thread \thethread, 
which will
execute the designated program. Prior to execution, the \syskernel
sets the merged file system as \thethread's root. The \syskernel also 
sets up a pipe between itself and \thethread, and redirects
\thethread's file descriptor 1 (stdout) to the write end of the pipe,
while reading from the other end of
the pipe. The \syskernel can, thereby, capture the output of
the task without omission or modification.
Note that IPC and network access are allowed as unquoted channels, where 
they play a role similar to the
ordinary file system on the VM  (Fig.~\ref{f:overlay}).

 \section{Preventing proof forgery}
\label{s:security}

Here we argue that, subject to the threat model in Section~\ref{s:threatmodel},
\sys ensures
that if the verifier
    accepts a proof containing \thequote, then someone ran
    $f$ on input \pubinput using image \fsimage
    and received \puboutput in a particular cloud $c$.
To be clear, a formally verified proof of this fact is difficult to
conceive, 
because Linux is part of the trusted computing base of \sys.
However, this limitation appears widely in systems 
    built on CVMs~(\S\ref{s:related}). With this in mind, our analysis involves two high-level steps and a
description of several supporting mechanisms.

First, we argue 
that the only way for a malicious prover to obtain a valid per-VM piece
of a proof~(\S\ref{s:design})
is to 
boot a \sys-enabled VM on the given cloud with a \syskernel{}.
Second, we argue that the only way to acquire a corresponding per-task proof is from a ProveTaskImpl
call~(Fig.~\ref{f:provetaskimpl}) that has not been interfered with.

\subsection{The per-VM piece of the proof cannot be forged}
\label{s:securitypervm}

The per-VM proof (\certakey, \attestationkey, \quotekernel) is valid
if it forms a verification chain, rooted in \cloudpk.
Under \sys's threat model (\S\ref{s:threatmodel}),
if this condition holds for a proof, then the prover
must have booted a VM (with the \syskernel) in the given cloud.
The reasoning is a mostly standard application of attestable boot; the details
are in Appendix~\ref{a:per-vm}.

\subsection{The per-task piece cannot be forged}
\label{s:securitypertask}

We 
state five properties below that hold for 
the \syskernel 
(Kernel Integrity, 
Membership Integrity, Image Integrity, Execution Integrity, and Attestation Integrity), 
and argue that the unforgeability of per-task proofs follows.

\subsubsection{Kernel Integrity}
\label{kernelintegrity}

Kernel Integrity means the prover cannot interfere with the \syskernel's execution
once the \syskernel boots.
This property is enforced by Lockdown~\cite{lockdown}, which closes channels
that can access or modify a running kernel, including
loading kernel modules, kexec, hibernation/suspend, debugfs,
BPF, /dev/mem, and /dev/kmem.
We acknowledge that Kernel Integrity assumes that 
Lockdown is comprehensive in blocking channels.
The verifier can be sure that Lockdown is indeed enabled 
by checking the per-VM proof~(\S\ref{s:securebootimpl}); the expected
kernel is built with Lockdown-related configurations, and the
expected command line specifies that those configurations are
enabled.

\subsubsection{Membership Integrity}
\label{membershipintegrity}
\label{s:membershipintegrity}

A task's \emph{benign execution} is defined to be an execution of 
the task that the
prover does not interfere with. Define \emph{members} as the task's first 
thread (\thethread, Fig.~\ref{f:preptaskimpl}) and every thread created from it, directly or transitively,
via \texttt{copy\_process} during benign execution. (Despite the name,
the method creates a new thread.)
We say a kernel provides Membership Integrity
if this kernel can 
distinguish whether a given thread is in \emph{members} during any execution 
(benign or not) of the task.

The \syskernel achieves Membership Integrity by giving every thread
a membership bit, stored as a field in the thread's LSM credential blob 
(per-thread security metadata that the kernel maintains).
When preparing \thethread,
the \syskernel sets its membership bit; when a new thread is created, the LSM credential-preparation hook 
is triggered,
and the \syskernel propagates the value of the membership bit to
the newly created thread.

A user-space attacker may try to forge this membership bit
by directly 
setting its own bit or by creating a thread that sets this bit, 
but neither can succeed; the \syskernel does not expose an interface for user-space to 
write the bit, and a new thread (except for \thethread) only inherits its 
creator's bit.

\subsubsection{Image Integrity}
\label{imageintegrity}

Image Integrity means that the files inside \fsimageram observed by members 
during execution are the versions that would be seen by the task during benign execution,
rather than attacker-substituted ones.
We decompose this into two levels of integrity:
(a)~the bytes inside \fsimageram should be frozen from the time it's loaded 
into RAM (Steps~\ref{f:preptaskimpl:1} and~\ref{f:preptaskimpl:2} in
Fig.~\ref{f:preptaskimpl}), 
and 
(b)~the path resolution in the overlay filesystem~(Fig.~\ref{f:overlay})
should not be hijacked.

The former is enforced via the seal flags~\cite{fgetseals}~(\S\ref{s:pertaskimpl}) and file-related LSM hooks 
on the backing inode of \fsimageram. The latter is enforced by the
mount-related LSM hooks~(\S\ref{s:pertaskimpl}).
Note that these hooks cannot 
control 
path resolution triggered by environment variables (for example,
\texttt{LD\_PRELOAD}). However, the \syskernel
clears
the environment variables when launching \thethread 
(in ProveTaskImpl; Fig.~\ref{f:provetaskimpl}, step~\ref{it:execute}).

What about dependency paths inside ELF files (for example, 
the paths to shared libraries) and paths where
the OS searches for dependencies 
(for example, the dynamic linker in \texttt{/etc/ld.so.preload})?
The attacker cannot hijack the resolution of these paths because of the
precondition, ultimately enforced by the verifier, that 
$f$ and $\fsimageram$ are \dependencycomplete~(\S\ref{s:design}).

\subsubsection{Execution Integrity}
\label{executionintegrity}
Execution Integrity means non-members cannot modify 
members' execution state (for example, memory, registers, 
and control flow).
Membership Integrity~(\S\ref{s:membershipintegrity}) implies that the \syskernel can distinguish members from non-members; 
hence it can block non-members' access 
to members' execution states 
via channels like
\texttt{ptrace}, \texttt{/proc/pid/mem}, \texttt{process\_vm\_writev}, and \texttt{mmap\_file}.
Moreover, the \syskernel is built with swapping disabled, closing off an
attack where the prover swaps out members' pages to a 
device and modifies the pages there.

Attacks based on signal manipulation are also blocked
because the \syskernel ensures \thethread terminates
normally before invoking 
QuoteTask (in ProveTaskImpl, Fig.~\ref{f:provetaskimpl}),
assuming that the program, $f$, 
handles signals and syscall failures
correctly~(\S\ref{s:design}). 
Specifically, \thethread either recovers from such events 
(for example, by retrying a syscall interrupted with \texttt{EINTR}), or
explicitly records them in its output.

\subsubsection{Attestation Integrity}
\label{attestationintegrity}
\label{s:attestationintegrity}

Define \emph{\sysattestation{}} as the set of functions in the \syskernel that carry out
steps~\ref{f:provetaskimpl:quotetask:1}--\ref{f:provetaskimpl:quotetask:5} of 
QuoteTask~(Fig.~\ref{f:provetaskimpl}), and
\emph{attestation commands} as the sequence of TPM commands issued
by those routines in a benign execution.
Attestation Integrity means that 
the quoted \pcrtwentythree{} value fetched by the \sysutility 
must be equal to the
value that results from replaying
the attestation commands in order.

We claim 
that \emph{any TPM command sent in an execution either belongs
to attestation commands, or else cannot change the TPM's
\pcrtwentythree{} value.}
The \syskernel enforces this property as follows.
It labels a thread (with an attestation bit inside
the LSM task blob, which 
is per-thread security metadata maintained by the kernel)
only when a thread traps 
to kernel mode and before it enters the \sysattestation; the \syskernel 
clears the label before the thread returns to user mode.
The label is checked inside the \syskernel's LSM hook,
\texttt{security\_tpm\_transmit},
and this hook
dominates (is en route to) any command that
can be sent to the TPM;
we justify this claim in Appx.~\ref{a:chokepoint-analysis}.
The checking
enforces that if the current thread is not labeled 
(hence it's not from the \sysattestation),
then it cannot send
any of the four TPM commands 
that could mutate
\pcrtwentythree{}.
(Appx.~\ref{a:pcr23-command-analysis} argues that these four TPM commands
are the only ones that need to be considered.)

Therefore, only the \sysattestation can change \pcrtwentythree{}.
The attacker has a remaining avenue: invoking \tpmquotenoargs{} to get a
``valid''
quote of \pcrtwentythree{}, which may have been adversarially
\extendnoargs{ed}, or \tpmquotenoargs{d} prematurely.
However, 
steps~\ref{f:provetaskimpl:quotetask:1}--\ref{f:provetaskimpl:quotetask:5}
of QuoteTask
(Fig.~\ref{f:provetaskimpl}) are protected by a lock in
the \syskernel, so the attacker cannot interleave multiple tasks. Thus,
at any moment in time, \pcrtwentythree{} holds the result of a
\resetnoargs{} followed by up to four \extendnoargs{s} of a single task.
We now argue that quoting such a prefix doesn't help an attacker. 

Recall that the verifier, given the prover's claimed tuple (image, path, args, out), 
computes the value that a
\resetnoargs{} followed by those four \extendnoargs{s}
would produce, and checks
that this equals the quoted value~(step~\ref{it:vtp:recompute} in VerifyTaskProof,
Fig.~\ref{f:protocol}).
Thus, for a quote from fewer than
four \extendnoargs{s} to look legitimate, the attacker would have to find a claim
whose four-extend value equals the value of that shorter chain.
Doing so would require a collision in the hash function or an
input that hashes to the reset value of \pcrtwentythree{}, both of which
are assumed to be computationally infeasible for SHA-256.

 \section{Experimental evaluation}
\label{s:eval}

\begin{newitemize}
\item What does \sys's prover cost, compared to baselines?
\item What does \sys's verifier cost, compared to baselines?
\item How do \sys's costs scale as task size increases?
\item How much work is required to adapt \sys to prove tasks?
\end{newitemize}

\paragraph{Baselines.} Our evaluation considers the following baselines:

\textbf{\normalbaseline.} To illustrate the ``price of
execution integrity'', this baseline simply runs computations on a normal VM.

\textbf{\teebaseline.} We want to understand the performance cost of \sys
relative to a hypothetical design built on TEEs. We are not aware of
such a design
(\S\ref{s:intro},\S\ref{s:thecase},\S\ref{s:related}), so our baseline
is the bare minimum required to run the computation using a Confidential VM~(CVM).
We take the approach of strictly limiting interaction with the
CVM~(\S\ref{s:intro}). Therefore,
the CVM must stream
in a task to prove from outside the CVM.
After it executes the task, the CVM generates the
proof, and returns it to the outside. That is the only user interaction.

\textbf{\zkpbaseline (Jolt).} A state-of-the-art
ZKP~(\S\ref{s:intro}) is Jolt~\cite{arun24jolt}. (Jolt is a 
SNARK~\cite{gentry11separating,bitansky12from}, which implies that its
proofs take the form of short certificates that can be checked
relatively efficiently.)
Jolt is an arithmetized~(\S\ref{s:intro})
RISC-V processor. The ZKP's input is a program consisting of ordinary RISC-V
instructions; the output is the alleged result of executing the input
program on a RISC-V
processor. 
Proof size and verifying time in Jolt
scale logarithmically in the running time of the RISC-V program and
linearly in the size of \pubinput and \puboutput.

\newcommand{\BenchMetaRows}{\input{data/bench-meta-rows.tex}}
\begin{figure}[t]
\centering
\small
\begin{tabular}{lrrrr}
\toprule
Benchmark & \fsimagedisk & hidden & \puboutput & Instructions \\
\midrule
\input{data/bench-meta-rows.tex} \end{tabular}
\caption{Sizes of the benchmarks in our evaluation.
Columns \fsimagedisk, hidden, and \puboutput
are the sizes of the task ($f$, \pubinput, and
all required dependencies),
the hidden input (outside \fsimagedisk),
and the output produced by the computation, respectively.
The last column lists the number of instructions required to
execute the computation.}
\label{fig:bench-meta}
\end{figure}
 
\paragraph{Benchmarks.} Our evaluation will use the benchmarks described
below;
Figure~\ref{fig:bench-meta}
quantifies these benchmarks. 
The $f$ and \fsimageram in all benchmarks are
\dependencycomplete~(\S\ref{s:design}).

\textbf{Validating and parsing secret input (\jwtbench).}
zkLogin, mentioned in the introduction, is a real-world application with millions of proofs~\cite{foteini25zklogin}
controlling access to a \$3.7~billion market~\cite{coinmarketcap}.
This benchmark takes Google's JSON Web Key Set (JWKS) as public input
    and a JWT as secret input.
It validates the JWT using the JWKS, and produces select fields as output.
The computation is implemented in \numLocJwtRust{} lines of Rust
using the \texttt{jwt-simple} library~\cite{jwtsimple}, and
is compiled
with static linking for use in \sys.

\textbf{Refutation checking (\unsatbench).} 
The input is a SAT instance for the pigeon-hole principle (PHP):
it encodes $m+1$ pigeons, $m$ holes, and a requirement (which of course
cannot be fulfilled) that no hole has more than one pigeon.
We use PHP because it's the original
and classic example of a SAT instance with a very 
large refutation proof~\cite{haken85intractability,
grosof22pigeonhole}.
The hidden input is such a refutation proof. 
The 
computation is the SAT refutation checker,
\texttt{DRAT-trim}~\cite{wetzler14drattrim,heule18drattrim},
compiled with static linking.
The checker ensures
that the refutation proof indeed establishes the
unsatisfiability of the SAT instance, and 
the output is a
short report about the run, including whether refutation was successful.
We experiment with $m \in \{6,9,12\}$.

\textbf{Artifact evaluation (\ssdobenchlp, \ssdobenchssdo).} 
We choose a
recently published artifact: SSDO~\cite{mao26fast,ssdocode}.
We consider two of the artifact's Python benchmarks:
a linear programming baseline (\ssdobenchlp)
and the authors' own traffic engineering algorithm (\ssdobenchssdo).
The outputs of both benchmarks are
runtime and normalized maximum link usage across
a set of demand matrices.
We package both benchmarks' code, Python interpreter, dependencies,
and input demand matrices into \fsimagedisk. 
More details about packing are in Section~\ref{s:evalcompat}.
There is no hidden input for either computation.

\paragraph{Metrics and method.}

Our experiments examine prover setup time, proving time, prover memory,
verifier setup time, verifying time, and proof size.
For the Unproved baseline, we often refer to the VM running the computation
as a ``prover'' for consistency with the other baselines.

For \sys, the \normalbaseline baseline, and the \teebaseline baseline,
we measure execution time by wall-clock time and
memory consumption by
peak RSS (maximum resident set size). We execute 10 runs for all experiments.
If not reported, standard deviation is less than 5\% of the mean.

By contrast, all of our ZKP results are estimates
as the benchmarks are too expensive to actually
run.
To estimate, we run Jolt's prover and verifier on
a simple program that repeatedly computes $x = 3x + 1$
for various numbers of iterations.
We record the number of RISC-V instructions proven, and use the measured
time, memory usage, and proof size to develop a cost model for Jolt's prover
and verifier. This cost model fits the data with R-squared values of 
0.96 or higher.

We also record the number of x86-64 instructions executed
when running the \normalbaseline baseline for each benchmark, treating
this number as a proxy (it is likely a lower bound)
for the number of RISC-V instructions that Jolt would have to prove.
We then use the aforementioned cost model to estimate Jolt's costs
for each benchmark.
To be generous to Jolt, we also
assume that execution can be proved in chunks of at most $2^{32}$ instructions~\cite{kothapalli22nova, kothapalli24hypernova},
saving prover setup time, verifier time, proof size, and prover memory at no cost to proving time.

\paragraph{Machines and resources.}
We evaluate \sys on Google Cloud Platform (GCP).
Our prover experiments run on an \verb+n2d-standard-16+
instance, with 16 vCPUs and 64~GB memory. 
\sys's prover runs with SEV enabled, because GCP requires SEV 
    for Shielded VM functionality, which itself is a precondition for
    GCP to supply a
    \attestationkey certificate~(\S\ref{s:design}) for a
    vTPM.
We do not enable other Shielded VM features. Note that this configuration is not a ``cheat'' because \sys's implementation
    does not assume it is running atop SEV, and does not use it.
By contrast, we run the \teebaseline baseline with SEV-SNP enabled, to
fit the CVM setup.

Our verifier experiments also run on the N2D series, specifically on
an \verb+n2d-standard-2+ instance, with 2 vCPUs and 8~GB memory.  GCP's N2D
series uses third-generation AMD EPYC Milan processors (AMD EPYC 7B13,
2.2~GHz).

For \zkpbaseline estimates, we use a
\verb+c4-standard-16+ instance (because the N2D
series disables instruction counting),
 with 16 vCPUs and 60~GB memory. The C4
machines in our experiments run Intel Xeon Scalable processors, 
2.30~GHz.  

Verifier VMs run Linux 7.0 (GCP's default); all others
run 
Linux~6.8, to align with the version the \syskernel is based
on~(\S\ref{s:impl}).

\definecolor{c-normal}{gray}{1.0}   \definecolor{c-tee}{gray}{1.0}      \definecolor{c-zk}{gray}{0.85}      \definecolor{c-ppe}{gray}{0.45}  

\pgfplotsset{
  bar normal/.style={draw=black, fill=c-normal,
    postaction={pattern=dots, pattern color=black}},
  bar tee/.style={draw=black, fill=c-tee,
    postaction={pattern=north east lines, pattern color=black}},
  bar ppe/.style={draw=black, fill=c-ppe},
  bar zk/.style={draw=black, fill=c-zk,
    postaction={pattern=crosshatch, pattern color=black}},
}
 \def\myxcoords{normal,gap1,sev-snp,gap2,ppe,gap3,jwt,unsat-6,unsat-9,unsat-12,ssdo-lp,ssdo-ssdo}
 \def\myxticks{jwt,unsat-6,unsat-9,unsat-12,ssdo-lp,ssdo-ssdo}
 \def\myxticklabels{{\noexpand\jwtbench},{\noexpand\unsatbench/6},{\noexpand\unsatbench/9},{\noexpand\unsatbench/12},{\noexpand\ssdobenchlp},{\noexpand\ssdobenchssdo}}
 
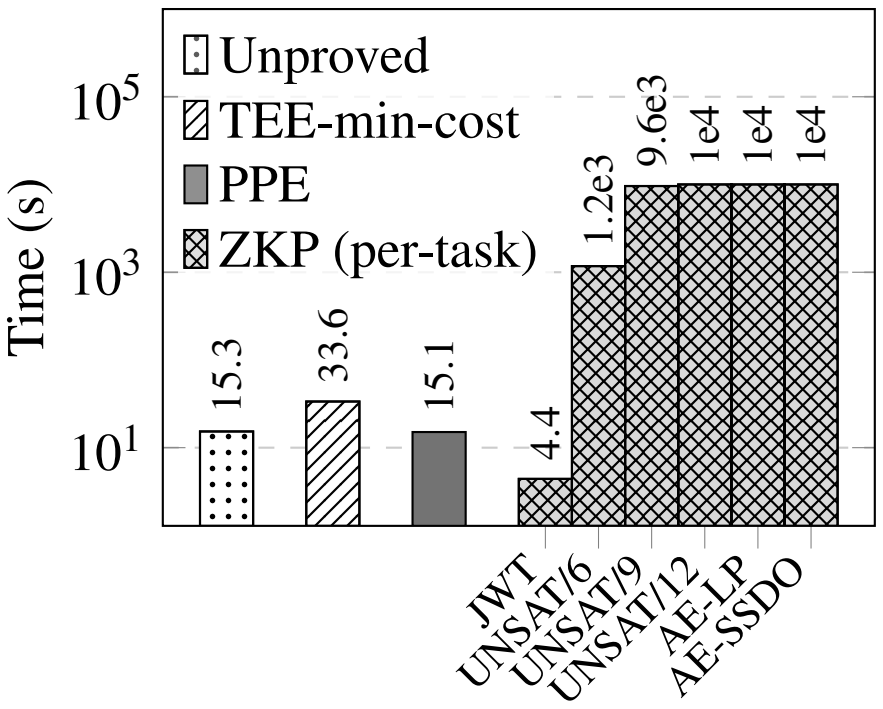
\begin{figure}[t]
\centering
\def\pnBarLabel{\pgfmathfloatparsenumber{\pgfplotspointmeta}\let\metaval\pgfmathresult
        \pgfmathfloatparsenumber{100}\pgfmathfloatlessthan{\metaval}{\pgfmathresult}\ifpgfmathfloatcomparison
            \pgfmathprintnumber[fixed, precision=1]{\pgfplotspointmeta}\else
            \pgfmathprintnumber[sci, precision=1,
                sci generic={mantissa sep={}, exponent={\mathrm{e}##1}}]
                {\pgfplotspointmeta}\fi
}
\begin{tikzpicture}
  \begin{axis}[
      width=\linewidth, height=5cm, 
      font=\normalsize,
      ybar, ymode=log, log origin=infty, ymax=1e6,
      yminorticks=false,
      ytick={1e1,1e3,1e5},
      ylabel={Time (s)}, y label style={font=\normalsize, yshift=-10pt,},
ymajorgrids=true,
      major grid style={dashed, gray!40},
      enlarge x limits={abs=12pt},
      bar shift=0pt, bar width=10pt, x=10pt,
      symbolic x coords/.expanded=\myxcoords,
      xticklabels/.expanded=\myxticklabels,
      xtick/.expanded=\myxticks,
      xticklabel style={rotate=45, anchor=east, font=\footnotesize},
      xtick pos=bottom,
      nodes near coords,
      point meta=rawy,
      nodes near coords style={
        font=\footnotesize, rotate=90, anchor=west,
        text=black,
},
      nodes near coords={\pnBarLabel},
      legend image code/.code={\draw [#1] (0cm,-0.1cm) rectangle (0.15cm, 0.15cm);
      },
      legend style={
        draw=none, 
        legend columns=1,
        legend cell align=left,
        fill=white, fill opacity=0.8, text opacity=1,
        inner xsep=1pt, inner ysep=1pt,
        at={(0.02, 0.98)},
        anchor=north west,
        font=\normalsize,
    },
  ]
    \addplot+[bar normal] 
      table [x=type, y=prover-setup-s, col sep=comma]
      {data/prover-setup/normal.csv};
      \addlegendentry{\normalbaseline}
    \addplot+[bar tee] 
      table [x=type, y=prover-setup-s, col sep=comma]
      {data/prover-setup/sev-snp.csv};
      \addlegendentry{\teebaseline}
    \addplot+[bar ppe] 
      table [x=type, y=prover-setup-s, col sep=comma]
      {data/prover-setup/ppe.csv};
      \addlegendentry{\sys}
    \addplot+[bar zk,
] 
      table [x=type, y=prover-setup-s, col sep=comma]
      {data/prover-setup/zk.csv};
      \addlegendentry{\zkpbaseline(per-task)}

  \end{axis}
\end{tikzpicture}
\vspace*{-1em}
\caption{Prover's setup time. On this axis, \sys is comparable to
\teebaseline; the dominant contribution is booting the VM.}
\label{fig:prover-setup}
\end{figure}

\definecolor{c-normal}{gray}{1.0}   \definecolor{c-tee}{gray}{1.0}      \definecolor{c-zk}{gray}{0.85}      \definecolor{c-ppe}{gray}{0.45}  

\pgfplotsset{
  bar normal/.style={draw=black, fill=c-normal,
    postaction={pattern=dots, pattern color=black}},
  bar tee/.style={draw=black, fill=c-tee,
    postaction={pattern=north east lines, pattern color=black}},
  bar ppe/.style={draw=black, fill=c-ppe},
  bar zk/.style={draw=black, fill=c-zk,
    postaction={pattern=crosshatch, pattern color=black}},
}
 \def\myxcoords{jwt,unsat-6,unsat-9,unsat-12,ssdo-lp,ssdo-ssdo}
 \def\myxticks{jwt,unsat-6,unsat-9,unsat-12,ssdo-lp,ssdo-ssdo}
 \def\myxticklabels{{\noexpand\jwtbench},{\noexpand\unsatbench/6},{\noexpand\unsatbench/9},{\noexpand\unsatbench/12},{\noexpand\ssdobenchlp},{\noexpand\ssdobenchssdo}}
 
\begin{figure}[t]
\centering
\begin{adjustbox}{max width=\linewidth}
\begin{tikzpicture}
  \begin{axis}[
    width=0.95\linewidth, height=6cm,
    font=\normalsize,
    ybar=0pt, ymode=log, ymax=1e13, log origin=infty,
ymajorgrids=true,
    major grid style={dashed, gray!40},
    label style={font=\normalsize},
    ylabel={Time (s)},
    ylabel style={
      font=\normalsize,
      yshift=-10pt,
    },
    yticklabel style={
      font=\normalsize,
      xshift=2pt
    },
    enlarge x limits={abs=18pt},
    x=35pt,  bar width=7pt,
    symbolic x coords/.expanded=\myxcoords,  xticklabels/.expanded=\myxticklabels,
    xtick/.expanded=\myxticks,
    xtick style={draw=none},
    xticklabel style={
      font=\footnotesize,
    },
    nodes near coords,
    point meta=rawy,
    nodes near coords style={
      font=\footnotesize, rotate=90, anchor=west,
      text=black,
},
    nodes near coords={\pgfmathfloatparsenumber{\pgfplotspointmeta}\let\metaval\pgfmathresult
      \pgfmathfloatparsenumber{100}\pgfmathfloatlessthan{\metaval}{\pgfmathresult}\ifpgfmathfloatcomparison
          \pgfmathprintnumber[fixed relative, precision=2]{\pgfplotspointmeta}\else
          \pgfmathprintnumber[sci, precision=1,
              sci generic={mantissa sep={}, exponent={\mathrm{e}##1}}]
              {\pgfplotspointmeta}\fi
    },
    legend image code/.code={\draw [#1] (0cm,-0.1cm) rectangle (0.15cm, 0.15cm);
    },
    legend style={
      draw=none, 
      legend columns=2,
      legend cell align=left,
      fill=white, fill opacity=0.8, text opacity=1,
      inner xsep=1pt, inner ysep=1pt,
      at={(0.02, 0.98)},
      anchor=north west,
      font=\normalsize,
  },
  ]
    \addplot+[bar normal] 
      table [x=type, y=prover-time-s, col sep=comma]
      {data/prover-proving/normal.csv};
      \addlegendentry{\normalbaseline}

    \addplot+[bar tee] 
      table [x=type, y=prover-time-s, col sep=comma]
      {data/prover-proving/tee.csv};
      \addlegendentry{\teebaseline}

    \addplot+[bar ppe] 
      table [x=type, y=prover-time-s, col sep=comma]
      {data/prover-proving/ppe.csv};
      \addlegendentry{\sys}

    \addplot+[bar zk] 
      table [x=type, y=prover-time-s, col sep=comma]
      {data/prover-proving/zk.csv};
      \addlegendentry{\zkpbaseline}

\draw[densely dotted] ({rel axis cs:0,0} |- {axis cs:jwt,3600})
          -- ({rel axis cs:1,0} |- {axis cs:jwt,3600})
          node[pos=0, anchor=south west, font=\footnotesize, inner xsep=1.5pt, inner ysep=0.4pt] {1 hr};
    \draw[densely dotted] ({rel axis cs:0,0} |- {axis cs:jwt,86400})
          -- ({rel axis cs:1,0} |- {axis cs:jwt,86400})
          node[pos=0, anchor=south west, font=\footnotesize, inner xsep=1.5pt, inner ysep=0.4pt] {1 d};
    \draw[densely dotted] ({rel axis cs:0,0} |- {axis cs:jwt,2592000})
          -- ({rel axis cs:1,0} |- {axis cs:jwt,2592000})
          node[pos=0, anchor=south west, font=\footnotesize, inner xsep=1.5pt, inner ysep=0.4pt] {1 mo};
    \draw[densely dotted] ({rel axis cs:0,0} |- {axis cs:jwt,31536000})
          -- ({rel axis cs:1,0} |- {axis cs:jwt,31536000})
          node[pos=0, anchor=south west, font=\footnotesize, inner xsep=1.5pt, inner ysep=0.4pt] {1 yr};

  \end{axis}

\end{tikzpicture}
\end{adjustbox}
\caption{Prover's per-task time. \sys's costs are comparable 
to \normalbaseline,
and lower than \teebaseline, except for \jwtbench.
For \teebaseline, the ratio of
standard deviation to mean varies from \numTeeCvMin\% to \numTeeCvMax\%, owing to network
jitter.}
\label{fig:prover-proving}
\end{figure}
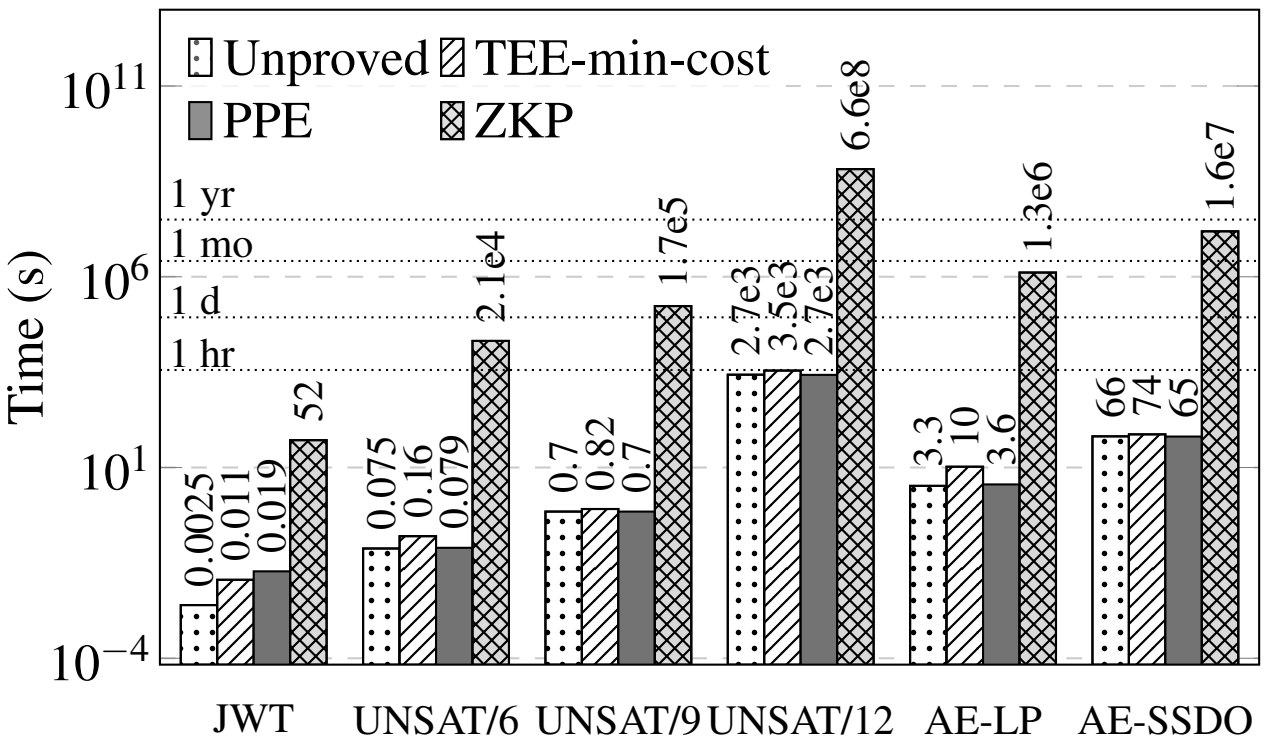

\definecolor{c-normal}{gray}{1.0}   \definecolor{c-tee}{gray}{1.0}      \definecolor{c-zk}{gray}{0.85}      \definecolor{c-ppe}{gray}{0.45}  

\pgfplotsset{
  bar normal/.style={draw=black, fill=c-normal,
    postaction={pattern=dots, pattern color=black}},
  bar tee/.style={draw=black, fill=c-tee,
    postaction={pattern=north east lines, pattern color=black}},
  bar ppe/.style={draw=black, fill=c-ppe},
  bar zk/.style={draw=black, fill=c-zk,
    postaction={pattern=crosshatch, pattern color=black}},
}
 \def\myxcoords{normal,gap1,tee,gap2,ppe,gap3,jwt,unsat-6,unsat-9,unsat-12,ssdo-lp,ssdo-ssdo}
 \def\myxticks{jwt,unsat-6,unsat-9,unsat-12,ssdo-lp,ssdo-ssdo}
 \def\myxticklabels{{\noexpand\jwtbench},{\noexpand\unsatbench/6},{\noexpand\unsatbench/9},{\noexpand\unsatbench/12},{\noexpand\ssdobenchlp},{\noexpand\ssdobenchssdo}}
 
\begin{figure}[t]
\centering
\def\pnBarLabel{\pgfmathfloatparsenumber{\pgfplotspointmeta}\let\metaval\pgfmathresult
        \pgfmathfloatparsenumber{100}\pgfmathfloatlessthan{\metaval}{\pgfmathresult}\ifpgfmathfloatcomparison
            \pgfmathprintnumber[fixed, precision=1]{\pgfplotspointmeta}\else
            \pgfmathprintnumber[sci, precision=1,
                sci generic={mantissa sep={}, exponent={\mathrm{e}##1}}]
                {\pgfplotspointmeta}\fi
}
\begin{tikzpicture}
  \begin{axis}[
      width=\linewidth, height=5cm, 
      font=\normalsize,
      ybar, ymode=log, log origin=infty, ymax=1e6,
      ymajorgrids=true,
      major grid style={dashed, gray!40},
      ylabel={Time (s)}, y label style={font=\normalsize, yshift=-10pt,},
      enlarge x limits={abs=26pt},
      bar shift=0pt, bar width=10pt, x=10pt,
      symbolic x coords/.expanded=\myxcoords,
      xticklabels/.expanded=\myxticklabels,
      xtick/.expanded=\myxticks,
      xticklabel style={rotate=45, anchor=east, font=\footnotesize},
      xtick pos=bottom,
      nodes near coords,
      point meta=rawy,
      nodes near coords style={
        font=\footnotesize, rotate=90, anchor=west,
        text=black,
},
      nodes near coords={\pnBarLabel},
      legend image code/.code={\draw [#1] (0cm,-0.1cm) rectangle (0.15cm, 0.15cm);
      },
      legend style={
        draw=none, 
        legend columns=1,
        legend cell align=left,
        fill=white, fill opacity=0.8, text opacity=1,
        inner xsep=1pt, inner ysep=1pt,
        at={(0.02, 0.98)},
        anchor=north west,
        font=\normalsize,
    },
  ]
    \addplot+[bar tee]
        table[x=type, y=verifier-setup-s, col sep=comma] 
        {data/verifier-setup/tee.csv};
        \addlegendentry{\teebaseline}

    \addplot+[bar ppe]
        table[x=type, y=verifier-setup-s, col sep=comma] 
        {data/verifier-setup/ppe.csv};
        \addlegendentry{\sys}
    
    \addplot+[bar zk,
]
        table[x=type, y=verifier-setup-s, col sep=comma] 
        {data/verifier-setup/zk.csv};
        \addlegendentry{\zkpbaseline}

  \end{axis}
\end{tikzpicture}
\vspace*{-1em}
\caption{Verifier's setup time. In \sys, the cost is dominated by
booting a VM.}
\label{fig:verifier-setup}
\end{figure}
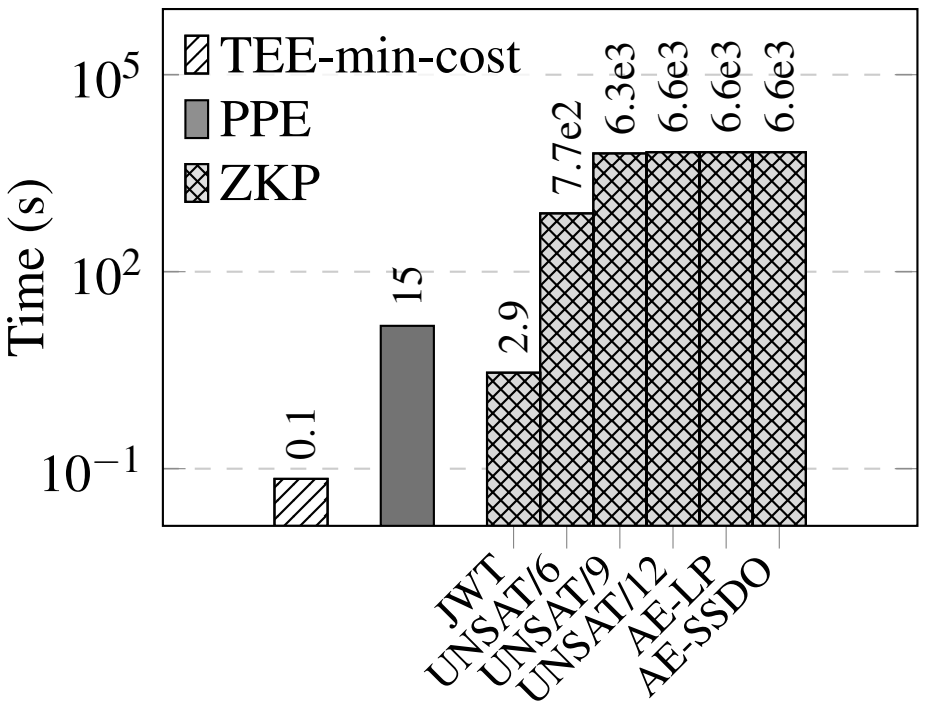

\subsection{Proving costs}
\label{s:evalprover}

We investigate the prover's setup time, proving time, and memory
consumption, for all (benchmark, baseline) combinations.

Prover setup time is
depicted in
Figure~\ref{fig:prover-setup}.
For \sys, this is the time from starting the VM until the 
\syskernel is booted and initialized, 
and \quotekernel is fetched~(\S\ref{s:design}, \S\ref{s:securebootimpl}).
For the \teebaseline baseline, this is the time to boot the CVM on GCP, which is pessimistic for
\sys because it doesn't include any attestation-related setup.
For the \normalbaseline baseline, this is the time to boot a normal VM.
For \zkpbaseline, the setup time combines two types
of cryptographic preprocessing.
The first is proportional to the chunk size ($2^{32}$) and is reusable
across all executions; the second
depends on the specific program being proven but is
effectively a small constant cost.

\Sys is comparable to the \normalbaseline baseline,
with over 98\% of \sys's setup time spent on booting the VM.

\definecolor{c-normal}{gray}{1.0}   \definecolor{c-tee}{gray}{1.0}      \definecolor{c-zk}{gray}{0.85}      \definecolor{c-ppe}{gray}{0.45}  

\pgfplotsset{
  bar normal/.style={draw=black, fill=c-normal,
    postaction={pattern=dots, pattern color=black}},
  bar tee/.style={draw=black, fill=c-tee,
    postaction={pattern=north east lines, pattern color=black}},
  bar ppe/.style={draw=black, fill=c-ppe},
  bar zk/.style={draw=black, fill=c-zk,
    postaction={pattern=crosshatch, pattern color=black}},
}
 \def\myxcoords{jwt,unsat-6,unsat-9,unsat-12,ssdo-lp,ssdo-ssdo}
 \def\myxticks{jwt,unsat-6,unsat-9,unsat-12,ssdo-lp,ssdo-ssdo}
 \def\myxticklabels{{\noexpand\jwtbench},{\noexpand\unsatbench/6},{\noexpand\unsatbench/9},{\noexpand\unsatbench/12},{\noexpand\ssdobenchlp},{\noexpand\ssdobenchssdo}}
 
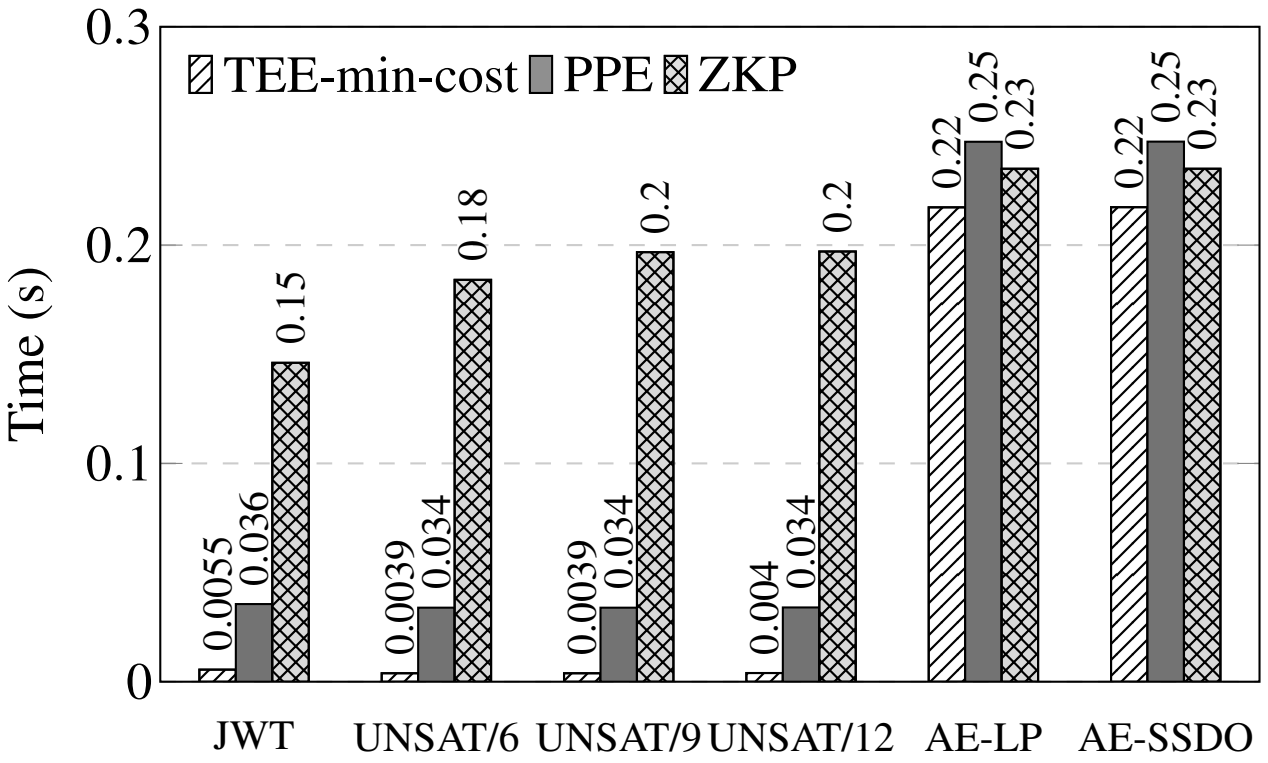
\begin{figure}[t]
\centering
\def\pnBarLabel{\pgfmathfloatparsenumber{\pgfplotspointmeta}\let\metaval\pgfmathresult
      \pgfmathfloatparsenumber{100}\pgfmathfloatlessthan{\metaval}{\pgfmathresult}\ifpgfmathfloatcomparison
          \pgfmathprintnumber[fixed relative, precision=2]{\pgfplotspointmeta}\else
          \pgfmathprintnumber[sci, precision=1,
              sci generic={mantissa sep={}, exponent={\mathrm{e}##1}}]
              {\pgfplotspointmeta}\fi
}
\begin{adjustbox}{max width=\linewidth}
\begin{tikzpicture}
  \begin{axis}[
    width=0.95\linewidth, height=6cm,
    font=\normalsize,
    ybar=0pt, ymin=0, ymax=0.3,
ymajorgrids, grid style={dashed,gray!40},
    label style={font=\normalsize},
    ylabel={Time (s)},
    ylabel style={
      font=\normalsize,
      yshift=-10pt,
    },
    yticklabel style={
      font=\normalsize,
      xshift=2pt
    },
    enlarge x limits={abs=18pt},
    x=35pt,  bar width=7pt,
    symbolic x coords/.expanded=\myxcoords,  xticklabels/.expanded=\myxticklabels,
    xtick/.expanded=\myxticks,
    xtick style={draw=none},
    xticklabel style={font=\footnotesize},
    nodes near coords,
    point meta=rawy,
    nodes near coords style={
      font=\footnotesize, rotate=90, anchor=west,
      text=black,
},
    nodes near coords={\pnBarLabel},
    legend image code/.code={\draw [#1] (0cm,-0.1cm) rectangle (0.15cm, 0.15cm);
    },
    legend style={
      draw=none, 
      legend columns=-1,
      legend cell align=left,
      fill=white, fill opacity=0.8, text opacity=1,
      at={(0.02, 0.98)},
      inner xsep=1pt, inner ysep=1pt,
      anchor=north west,
      font=\normalsize,
  },
  ]
    \addplot[bar tee] 
      table [x=type, y=verify-s, col sep=comma] 
      {data/verifier-verifying/tee.csv};
      \addlegendentry{\teebaseline}
    \addplot[bar ppe]
      table [x=type, y=verify-s, col sep=comma] 
      {data/verifier-verifying/ppe.csv};
      \addlegendentry{\sys}
    \addplot[bar zk,
] 
      table [x=type, y=verify-s, col sep=comma] 
      {data/verifier-verifying/zk.csv};
      \addlegendentry{\zkpbaseline}

  \end{axis}
\end{tikzpicture}
\end{adjustbox}
\caption{Verifier's per-task time. 
\sys's cost exceeds \teebaseline's by a constant; for both, 
the cost grows for benchmarks with large input and output.
}
\label{fig:verifier-verifying}
\end{figure}

Figure~\ref{fig:prover-proving} depicts per-task proving time.
For \sys, this measures
from when the prover invokes the \sysutility to when it
receives a proof~(\S\ref{s:design}, \S\ref{s:pertaskimpl}).
We charge the \teebaseline baseline for the time to stream the proving task into the
CVM (as described above) and
to execute the task in the CVM. 
This accounting is pessimistic to \sys because a true design based on
TEEs would also have to quote the execution.

With the exception of \jwtbench,
\sys's costs are within \numPPENormalMax\% of \normalbaseline.
\Sys's costs are lower than \teebaseline by 
\numPPEUnderTeeMin\% to \numPPEUnderTeeMax\%, because
\teebaseline pays additional costs associated with
streaming input into the VM and using SEV-SNP hardware.
The anomalous \jwtbench result is because the task is small
enough that the additional costs of \teebaseline are outweighed by 
\sys's task preparation and attestation handling~(\S\ref{s:pertaskimpl}).
The cases where \sys is faster than \normalbaseline
owe to normal variation in VM performance across
time, and not to any speedup from \sys.
For example, the mean runtime of the same benchmark (\mbox{\unsatbench/12}) on the 
same VM (\normalbaseline) varied by up to \numNormalDaySpread\%
across days.

We also evaluated memory consumption.
Larger
computations used more memory; we did not
observe significant differences between \sys and the
measured baselines.
Estimates of the \zkpbaseline baseline, however,
were starkly different: 400$\times$ to 30,000$\times$
more memory (depending on the benchmark) than \sys and the other baselines.

\subsection{Verifying costs and communication costs}
\label{s:evalverifier}

We investigate the verifier's setup time, verifying time, and 
proof size. 
We do not consider the \normalbaseline
baseline for these metrics because it has no verifier and no proof.

Figure~\ref{fig:verifier-setup} depicts
the verifier's setup time.
The verifier setup for \sys is VerifyVM
(Fig.~\ref{f:protocol}).
The verifier setup for \teebaseline involves checking
the attestation report of the TEE;
this is similar to VerifyVM but is rooted in trust of the TEE
manufacturer rather than in the cloud provider.
The verifier setup for
\zkpbaseline is a cryptographic
preprocessing step, similar to that in the
prover~(\S\ref{s:evalprover}).

As with proving,
the \zkpbaseline preprocessing time depends on the benchmark. Both the
\teebaseline baseline and \sys have constant setup costs across
benchmarks because these costs are incurred once per VM. 
The \teebaseline
baseline is more efficient than \sys largely because \sys pays to
boot a separate VM~(\S\ref{s:design}),
while we assume (pessimistically for \sys) that
\teebaseline has no analogous cost.

\begin{figure}[t]
\centering
\footnotesize
\setlength{\tabcolsep}{3.5pt}
\newcommand{\ProofSizeCompRows}{\input{data/proof-size-comp-rows.tex}}
\newcommand{\ProofSizeZkRows}{\input{data/proof-size-zk-rows.tex}}
\begin{subtable}[t]{0.6\linewidth}
\centering
\begin{tabular}[t]{lrr}
\toprule
Component & \teebaseline & \sys \\
\midrule
\input{data/proof-size-comp-rows.tex}
\end{tabular}
\label{fig:proof-size-alt-comp}
\end{subtable}\hfill
\begin{subtable}[t]{0.38\linewidth}
\centering
\begin{tabular}[t]{lr}
\toprule
Benchmark & \zkpbaseline \\
\midrule
\input{data/proof-size-zk-rows.tex}
\end{tabular}
\label{fig:proof-size-alt-zk}
\end{subtable}
\noindent
\parbox[t]{0.6\linewidth}{\medskip\centering (a) \teebaseline{} and \sys}\hfill
\parbox[t]{0.38\linewidth}{\medskip\centering (b) \zkpbaseline{} (estimated)}
\par
\caption{Proof size, decomposed for
\teebaseline and \sys.}
\label{fig:proof-size-alt}
\end{figure}

Figures~\ref{fig:verifier-verifying} and \ref{fig:proof-size-alt}
depict 
the verifying time and proof size. 
For \sys, the verifying time
is VerifyTaskProof (Fig.~\ref{f:protocol}).
For the \teebaseline baseline,
this is just the time to hash the computation, input, and output.
We consider this a lower bound for the verification cost in the \teebaseline
model (thus, pessimistic to \sys) because verification would have to hash the expected
computation, input, and output, and check that these digests match
those in a hypothetical attestation.

\sys's total verifying time is under 0.25\,s for all benchmarks, 
which is acceptable for a computationally constrained verifier.
Compared to \teebaseline, \sys spends additional time (30\,ms) 
in checking the per-task quote.
Costs for both \sys and \teebaseline grow 
noticeably for tasks with large public input and output. We study this scaling
in Section~\ref{s:scaling}.

For the proof sizes, \sys's full proof~(\S\ref{s:design}) is measured;
\teebaseline is measured as the certificate plus the attestation report of 
the SEV-SNP CVM (that is, the per-VM quote);
that certificate's corresponding key signs the attestation report.
\Sys and the \teebaseline are comparable
while the \zkpbaseline proofs are about 2 orders of magnitude
larger.

\subsection{Scaling behavior}
\label{s:scaling}

We also investigated how \sys's proving 
and verifying overhead scales
with \fsimagedisk size, hidden input size, output size, and the \normalbaseline
baseline's runtime.
We did so by using a workload based on hashing and deriving a cost model,
depicted in Figure~\ref{tab:scaling}.
As expected, \sys's prover scales linearly in all of these parameters
while the verifier only scales linearly in the \fsimagedisk
and output sizes.
This is expected because
\sys's prover must hash the \fsimagedisk,
and output, execute the program, process
the hidden input,
and perform a constant amount of additional work.
Meanwhile, the verifier does not interact with the hidden input
or execute the program, so it avoids costs associated with those parameters.
Appendix~\ref{a:scaling} details the microbenchmark's methodology.

\begin{figure}[t]
\centering
\footnotesize
\setlength{\tabcolsep}{2.5pt}
\begin{tabular}{lrrrrrrr}
\toprule
 & $I$ & $H$ & $O$ & $W$ & const. & $R^{2}$ & RMSE \\
 & ms/MB & ms/MB & ms/MB & ms/ms & ms & & ms \\
\midrule
Prover & $\numSynthI$ & $\numSynthH$ & $\numSynthO$ & $\numSynthW$ & $\numSynthConst$ & $>\numSynthRsq$ & $\numSynthRmse$ \\
Verifier & $\numSynthVerifierSlope$ & $0$ & $\numSynthVerifierSlope$ & $0$ & $\numSynthVerifierFixed$ & $>\numSynthVerifierRsq$ & $\numSynthVerifierRmse$ \\
\bottomrule
\end{tabular}
\caption{ Multi-linear regression cost model for \sys's prover and verifier costs
of the form
$\textit{cost} = \beta_I I + \beta_H H + \beta_O O + \beta_W W + \beta_{\mathrm{const}}$
where $I$, $H$, and $O$ are sizes of
\fsimagedisk, hidden input, and \puboutput respectively,
and $W$ is the \normalbaseline execution time of the task.
}
\label{tab:scaling}
\end{figure}
 
\subsection{Compatibility}
\label{s:evalcompat}

We were able to apply \sys to the \jwtbench and 
\unsatbench benchmarks without
modifying their code: the programs already output to stdout,
and they easily
compile statically.
The \ssdobenchlp and \ssdobenchssdo benchmarks
required modifying \numLocSsdoModified{} lines of Python code (out of
2172 total in the codebase), to send output to stdout
rather than a file~(\S\ref{s:pertaskimpl}). In addition,
we wrote a \numLocSsdoSetup-line
configuration script to package the codebase
using \verb+cx_Freeze+~\cite{cxfreeze},
allowing for the scripts, interpreter, and libraries to be placed in an
\fsimagedisk~(\S\ref{s:pertaskimpl}).

 \section{Related approaches to execution integrity}
\label{s:related}

\textbf{Succinct cryptographic proofs.}
These techniques are referred to under many overlapping names including
    SNARKs, SNARGs, arguments, interactive proofs, PCPs, and ZKPs.
The foundations date to the 1980s and
1990s~\cite{arora98proof,arora98probabilistic,goldwasser89knowledge,babai85trading,babai91checking,lund92algebraic,shamir92ip,kilian92note,micali00computationally,brassard88minimum},
and the concept of execution integrity appears in some
of these
works~\cite{babai91checking,micali00computationally,goldwasser15delegating,gennaro13quadratic,ishai07efficient}.
Though the area began as pure theory, it crossed over to practice, and found
application in real-world blockchains.
We cannot hope to cite all of the work, so we point to
surveys~\cite{walfish15verifying}\cite[Ch.19]{thaler23proofs} but note
that a state-of-the-art system for producing SNARKs is Jolt~\cite{arun24jolt}
(\S\ref{s:eval}).
Despite the astonishing progress, no work in this area
could handle systems-scale workloads~(\S\ref{s:problemstatement}).

\textbf{TPMs.} 
TPMs~(\S\ref{s:background}) have their
roots in tamper-resistant hardware
(such as the IBM 4758~\cite{ibm4758}, smart cards~\cite{naccache1996cryptographic}, 
and Hardware Security Modules)
designed to perform specific security-sensitive tasks.
These designs coalesced
into the TPM, which researchers
realized could
    attest to the state of an otherwise untrusted machine~\cite{schear26keylime}.
Building on observations by Marchesini et al.~\cite{marchesini03experimening},
Sailer et al.~\cite{sailer04design} 
used the TPM to attest to the evolution of the full software stack running on
a machine. The system used LSM hooks to identify files that are loaded into memory
to be executed.
This required invasive tracking of the software stack.
Additionally, the system did not achieve public verifiability or
non-interactivity~(\S\ref{s:designgoals}).
\sys follows in this tradition but avoids these limitations
while targeting cloud computing.

Flicker~\cite{mccune08flicker} pauses OS execution,
runs a small program,
attests to it with a TPM,
and then resumes the OS.
This provides execution integrity for this program and can interactively prove execution 
to a verifier.
TrustVisor~\cite{mccune10trustvisor} improved on Flicker;
it also virtualized TPM operations using
    a rudimentary vTPM. Again,
the resulting proofs of execution integrity were not
    publicly verifiable or non-interactive~(\S\ref{s:designgoals}).

\textbf{Enclaves.}
To provide execution integrity and confidentiality to applications,
hardware manufacturers introduced \emph{enclaves}~\cite{intelsgx}.
However, enclaves have limited memory, slower execution speeds than normal processors
(owing to the need to encrypt/decrypt
memory),
and require heavily modifying typical applications.
Several works provide solutions to these problems for unmodified
Windows applications~\cite{baumann14shielding}
and Linux
applications~\cite{arnautov16scone,tsai17graphenesgx,shen20occlum}.
Like \sys, they encapsulate applications with their dependencies,
need special mechanisms for capturing and handling I/O,
and trust an OS-like interface.
Many researchers built on these works, and here we
can cite only a portion~\cite{schuster15vc3, dauterman2022reflections, giantsidi2022treaty, akkus24praas,hunt16ryoan,shinde17panoply, enclavisor, tramer18slalom}.
PraaS~\cite{akkus24praas} has a similar motivation to \sys in that it provides
portable proofs of execution integrity. 
PraaS, however, still relies on enclaves, which \sys avoids.

\textbf{Confidential VMs.}
The state of the art in TEEs is confidential VMs (CVMs),
    including GPU support~\cite{nvidiacc}.
CVMs focus primarily on confidentiality for entire VMs.
This helps expressivity but it does mean that
    the guest OS becomes part of the TCB.
There is a trend toward hybrid
architectures~\cite{zhang25erebor,ahmad24veil,coconutsvsm,sabanic2026wallet}
that lower the TCB inside the VM via a smaller run-time security monitor that runs in
a special hardware mode in the TEE.
Commercial offerings abound for CVM-based products~\cite{edgeless, decentriq, duality,
secretarium}.
Naturally, the hot application area is private AI workloads~\cite{tinfoil, opaque, phala,
dstack}.
We call attention to concurrent work,
Proof of Cloud~\cite{rezabek26proof},
which binds an executing CVM to a particular cloud provider.
Like \sys, it places trust in the cloud provider.
However, none of these CVM works are oriented toward our problem
statement~(\S\ref{s:problemstatement}); they cannot be used in their
current form to provide publicly verifiable, non-interactive proofs of execution integrity~(\S\ref{s:thecase}).

\textbf{Certificates of execution integrity.}
Work discussed above does not offer publicly verifiable proofs.
Several other systems, based in trusted hardware,
do produce such proofs~\cite{xavier2018erasmus,
stumpf2008platformattestation, moyer2012swt, zhang2015cloudmonatt,
lo2018vbutton, hugenroth25attestable}, but in contrast to \sys, their
proofs establish
that a machine is in a good state (for example, that a particular software stack
is running) or in the case of VButton~\cite{lo2018vbutton}, that a human performed a specific action.

An exception to the above is Attestable
Builds~\cite{hugenroth25attestable} (ABs), which provides a publicly
verifiable
proof of a build process running inside a
CVM. Careful inspection of the work indicates that ABs also
need to trust cloud software; beyond that, their model is more akin to
a ``hard-coded VM''~(\S\ref{s:intro}) so does not meet our
goals~(\S\ref{s:problemstatement}).

\textbf{Other approaches to execution integrity.}
A classic solution is replication~\cite{castro02practical}, but
replication does not, in and of itself, provide a transferable proof
relating the inputs and outputs of an execution.
Of course, consensus, together with a visible ledger as in
blockchain~\cite{nakamoto2008bitcoin}, \emph{does} provide such a proof; however,
running systems-style workloads~(\S\ref{s:problemstatement}) off-chain
and placing a ZKP on-chain would run into the overheads mentioned
earlier.
AVM~\cite{haeberlen10accountable} provides execution integrity, but 
    verification requires re-execution, contra our efficiency goal.
Re-execution on a trusted substrate can be
accelerated~\cite{awad2019execution,awad22enclave,tan17efficient,tzialla24efficient,vikram09ripley},
but these techniques work only for certain computations, such as web
applications.
 \section{Discussion}
\label{s:discussion}
\label{s:disc}

\Sys meets its goals~(\S\ref{s:problemstatement}).
It handles workloads that ZKPs cannot~(\S\ref{s:eval}).
Its prover generally incurs less than 10\% overhead
compared to unproved executions~(\S\ref{s:evalprover}). Its
verifier is efficient and scales only with a task's input and output
size~(\S\ref{s:evalverifier}). Applying \sys required few changes in our benchmark
applications~(\S\ref{s:evalcompat}).
Finally, the architecture of \sys indeed allows for interactive use, as
we observed first-hand.

Of course, our work here has limitations.  Not every application or
workload can run under \sys, given the restrictions on tasks (such as
no writable shared memory; \S\ref{s:pertaskimpl}).
We do not yet know how
restrictive these  will be in practice. We can say anecdotally that we did
not cherry-pick; the applications that we decided to benchmark were
chosen because they matched the problem statement (namely that a proof of
integrity was called for). Happily, they did fit into \sys.

A more serious limitation is that the Linux kernel has a famously large
attack surface, so our analysis in Section~\ref{s:security} may have
overlooked attack vectors.
On the other hand, \sys is not \emph{less} secure than using a
CVM for an integrity proof would be; there, too, the setup would have to
defend against a prover with full access to the system call
interface~(\S\ref{s:problemstatement}).

There are natural extensions to \sys. First, it may be possible to
relieve the verifier of booting a VM in the
cloud~(\S\ref{s:securebootimpl}), if a cloud provider published an
expected event log. Another extension would lower the required trust
in a given cloud 
provider but imposes greater proving costs:
replicate the computation on two clouds, and each 
would do exactly what \sys's prover does.

The bottom line is that, despite its imperfections, we believe the model
here is new. One way to understand our work is that with each successive
generation of secure hardware, the guarantees and mechanisms grow
ever more baroque, and yet the technology continues to suffer setbacks
from attacks and complexity.
What \sys demonstrates is that, for a proof of execution
integrity, in an environment where the cloud is trusted anyway, \emph{the
humble TPM is all you need.}

\bibliographystyle{plain}
\bibliography{venues,references}
\SubmitEnd{}

\clearpage
\appendix
\SubmitBegin{supplement-submit}
\section{Unforgeability analysis of per-VM proof}
\label{a:per-vm}

We flesh out the argument that Section~\ref{s:securitypervm} deferred.

The first component in the per-VM proof is \certakey.
Recall that \certakey is a signature, verifiable by
\cloudpk~(\S\ref{s:background}).

A prover has two options for getting something that appears to be a
valid \certakey.
One is to obtain the corresponding secret key, which
requires compromising the cloud or breaking cryptography;
both are outside \sys's threat model~(\S\ref{s:threatmodel}).
The other option is to coerce the cloud to sign something,
but that happens only when one calls \certifynoargs{} in a VM on that cloud.

This implies that, at a minimum, a prover needs to boot a VM with a vTPM in the cloud,
call \createkeynoparens{} to produce an attestation key \attestationkey, and invoke
\certifynoargs{} on \attestationkey.
Thus, \certakey certifies an attestation key
for which the corresponding secret key is inaccessible.
Furthermore, the only way for a prover to obtain any signatures verifiable
by \attestationkey is to call \tpmquotenoargs{}, \emph{in the same VM},
with \attestationkey as the signing key.

A malicious prover 
also needs to get \quotekernel via the vTPM interface from within the
same VM. Note that the prover is not obligated to use the \syskernel.
Moreover, the prover may equivocate about
the event log~(\S\ref{s:securebootimpl}).
We consider three ways a malicious prover might obtain a \quotekernel
consistent with the \syskernel while instead
booting a different kernel.

(1)~\emph{Boot without \secureboot~(\S\ref{s:background},
\S\ref{s:securebootimpl}) enabled,
\extendnoargs{} convincing digests to PCRs
  after boot, and then call \tpmquotenoargs{}.}
This path is ruled out because modern cloud platforms require
\secureboot before providing vTPM access.

(2)~\emph{Boot with \secureboot enabled, with a
different
kernel whose digest matches the digest of
the \syskernel.} 
This would violate a property of the cryptographic hash
function.

(3)~\emph{Boot with \secureboot enabled and then, after boot, tamper with the event log and PCRs before calling
\tpmquotenoargs{}.} 
This path is prohibited.
First, in cloud settings, the digest of the kernel is located in a well-known place
in the event log; this allows the verifier to check whether the digest of
the \syskernel is covered by \quotekernel~(\S\ref{s:securebootimpl}).
Second, recall that
the non-resettable PCRs involved in \quotekernel cannot be reset
after boot~(\S\ref{s:securebootimpl}); extending them would produce
values different from what the verifier gets from a legitimate boot
(in VerifyVM in Fig.~\ref{f:protocol}).

\begin{figure*}[t]
\centering
\small
\begin{tabular}{@{}llp{0.6\textwidth}@{}}
\toprule
TPM command & Spec.\ \S & Effect on PCRs \\
\midrule
\texttt{TPM2\_PCR\_Extend}           & 22.2 & Writes: extends the selected PCR. \\
\texttt{TPM2\_PCR\_Reset}            & 22.8 & Writes: resets the selected PCR. \\
\texttt{TPM2\_PCR\_Event}            & 22.3 & Writes: hashes event data, then extends the selected PCR. \\
\texttt{TPM2\_EventSequenceComplete} & 17.9 & Writes: completes an event sequence by extending the selected PCR. \\
\midrule
\texttt{TPM2\_PCR\_Read}      & 22.4 & Reads only: returns the selected PCR values. \\
\texttt{TPM2\_Quote}          & 18.4 & Reads only: signs a digest of the selected PCRs. \\
\texttt{TPM2\_PolicyPCR}      & 23.7 & Reads only: computes a policy digest over the selected PCRs. \\
\texttt{TPM2\_Create}         & 12.1 & Reads only: copies the selected PCRs into creation data. \\
\texttt{TPM2\_CreatePrimary}  & 24.1 & Reads only: same as \texttt{TPM2\_Create}. \\
\texttt{TPM2\_Shutdown}       & 9.4  & Reads only: copies state-saved PCRs into non-volatile memory. \\
\texttt{TPM2\_Startup}        & 9.3  & Rejected after boot: a later Startup fails with \texttt{TPM\_RC\_INITIALIZE}. \\
\bottomrule
\end{tabular}
\caption{List of TPM commands that can read or modify PCR values. Only the
first four can mutate \pcrtwentythree{}, and 
\texttt{security\_tpm\_transmit} (inside the \syskernel)
rejects them unless
they belong to \sysattestation~(\S\ref{attestationintegrity}). 
The other seven only read PCRs or will be rejected after boot,
so the \syskernel forwards them to the TPM unchanged.
Section numbers refer to TPM~2.0 Part~3 (Commands), Version~185~\cite{tpm2.0}.
}
\label{fig:pcr23-commands}
\end{figure*}
 
\section{Attestation Integrity analysis}

\label{a:attestation-integrity}

\subsection{Security checks dominate invocations of the TPM}
\label{a:chokepoint-analysis}

We justify the claim from Section~\ref{s:attestationintegrity} that 
\texttt{security\_tpm\_transmit} dominates (is en route to) any command
that can be sent to the TPM. We use
Coccinelle~\cite{lawall2018coccinelle}, a C source-matching tool.
We split the target claim into the following three sub-claims:
first, in \texttt{tpm\_transmit}, the call to
\texttt{security\_tpm\_transmit} dominates the
call to \texttt{tpm\_try\_transmit};
second, only \texttt{tpm\_transmit} calls \texttt{tpm\_try\_transmit};
third, only \texttt{tpm\_try\_transmit} invokes the \texttt{struct
tpm\_chip}'s send operation.

To illustrate, we give the Coccinelle
snippet for the first sub-claim below. Lines 7-8 match any pattern
where, within a procedure, a 
call to \texttt{tpm\_try\_transmit} is not preceded by a call to 
\texttt{security\_tpm\_transmit}. This match is empty, implying the
sub-claim.

\lstdefinestyle{codesnippet}{
  basicstyle=\ttfamily\footnotesize,
  columns=fixed,
  basewidth=0.5em,
  keepspaces=true,
  numbers=left,
  numberstyle=\normalfont\footnotesize,
  numbersep=1.2em,
  xleftmargin=1.6em,
  frame=none,
  breaklines=true,
  showstringspaces=false,
  morekeywords={exists,position,when},
  keywordstyle=\color{blue},
  stringstyle=\color{red},
  commentstyle=\color{black!60},
  aboveskip=0.8em,
  belowskip=0.8em,
}

\begin{lstlisting}[language=C, style=codesnippet]
@bad exists@  // rule's name
position p;   // mark the matching position (if any)
@@

ssize_t tpm_transmit(...)
{ // pattern to match
  ... when != security_tpm_transmit(...)
  tpm_try_transmit@p(...)
  ...
}
\end{lstlisting} 
\subsection{\pcrtwentythree{} Command Analysis}
\label{a:pcr23-command-analysis}

A user-space attacker can access the TPM device only by triggering the
\syskernel to send TPM commands to the TPM device.  That is because the
prover has no physical access to the cloud
platform~(\S\ref{s:threatmodel}) and because inside the cloud's VM, the
vTPM is exposed only to the kernel.

There are \textasciitilde130 
such commands in total, and their specifications
can be found in the TCG TPM standards~\cite{tpm2.0}.
To find an exhaustive list of commands that mutate \pcrtwentythree{} values, one could 
read these specifications (prose, tables, and pseudocode), 
but it's easy to make mistakes. For accuracy and expedience, we instead 
apply Coccinelle to the official C reference implementation of a
TPM~\cite{microsofttpm}.
We assume that this reference implementation is a sound and 
complete materialization of the specification, that is, it exhibits exactly 
the behaviors that the specification requires.

Inside the reference implementation, PCR values are stored in a global array,
\texttt{s\_pcrs}. We start by searching for uses of this array.
There are two hits: \texttt{GetPcrPointer} and \texttt{PCRAllocate}.
The latter merely takes the size of the array, so we ignore it
and follow the former.
We collect the functions that call \texttt{GetPcrPointer},
then follow each of those functions' callers
until either there is no further caller or we reach a \texttt{TPM2\_*} command entry.
This process yields 11 \texttt{TPM2\_*} functions, 
which form our candidate set and
are listed in Figure~\ref{fig:pcr23-commands}.

We then read these commands' specifications~\cite{tpm2.0} 
to determine whether they could be used by a user-space attacker 
to mutate \pcrtwentythree{} values. We drop the ones that only read the PCRs or cannot
 be accepted by the TPM after boot.
Four \texttt{TPM2\_*} commands remain:
\texttt{TPM2\_PCR\_Extend},
\texttt{TPM2\_PCR\_Reset},
\texttt{TPM2\_PCR\_Event},
and \texttt{TPM2\_EventSequenceComplete}. Those are what the \syskernel TPM LSM hook must deny, and the \syskernel
indeed does so~(\S\ref{s:attestationintegrity}).

 \section{Details of scaling analysis}
\label{a:scaling}

This appendix describes the method for deriving \sys's cost model
in Figure~\ref{tab:scaling}.

We consider a computation that
repeatedly computes the SHA-256 compression function.
This computation is chosen so that we can independently adjust
the number of compressions being executed and
the sizes of the \fsimagedisk, hidden input, and \puboutput.
We label the number of SHA-256 compressions with $N$,
and the aforementioned sizes with the variables $I$, $H$, and $O$, respectively.

We execute this computation in the \normalbaseline{} baseline and
in \sys.
For the former, we record the execution time, which we label with the
variable $W$.
For the latter, we record the
proving and verifying times, \textit{cost-p} and \textit{cost-v} respectively.

The cost model is a pair of multi-linear regressions, one for proving
and one for verifying, in the variables
$I$, $H$, $O$, and $W$, of the form:
\[\textit{cost} = 
\beta_I \cdot I + \beta_H \cdot H + \beta_O \cdot O + \beta_W \cdot W + \beta_{\mathrm{const}}.\]
For both the prover and verifier, when generating data for this regression,
we first fix default values of
$N = 5\times10^4$,
$I$ = \numSynthPack{} (the packed program alone),
$H = 0$, and 
$O = 100$~B
and then independently vary each variable while keeping the others fixed.
This is reasonable as we are interested in the main effects:
$\beta_I$, $\beta_H$, $\beta_O$, $\beta_W$,
and we know from the design of \sys that the
interaction coefficients are 0.

We vary $N$ over the set
\[\{1, 10, 10^2, \dots, 10^6\} \cup \{10^7, 2\cdot10^7, \dots, 9\cdot10^7\},\]
and $I$, $H$, and $O$ over the set
\[\{10, 20, \dots, 100\}\text{~MB}\; \cup \{1, 2, \dots, k\}\text{~GB},\]
where $k = 10$ for the prover and $k = 6$ for the verifier.
The verifier's range is smaller
because the verifier machine we use (\verb+n2d-standard-2+,
\S\ref{s:eval}) has only 8~GB of memory.

 \SubmitEnd{}

\end{document}

%% file: data/bench-meta-rows.tex
\jwtbench & 1.59\,MB & 1.00\,KB & 129\,B & $9.00{\times}10^{5}$ \\
\unsatbench/6 & 984\,KB & 7.58\,KB & 441\,B & $5.02{\times}10^{8}$ \\
\unsatbench/9 & 988\,KB & 1.09\,MB & 452\,B & $4.12{\times}10^{9}$ \\
\unsatbench/12 & 992\,KB & 1.00\,GB & 471\,B & $1.60{\times}10^{13}$ \\
\ssdobenchlp & 278\,MB & --- & 95.9\,KB & $3.12{\times}10^{10}$ \\
\ssdobenchssdo & 278\,MB & --- & 96.2\,KB & $3.75{\times}10^{11}$ \\
\bottomrule

%% file: data/proof-size-comp-rows.tex
Certificate & 1.84\,KB & 2.05\,KB \\
Attestation key & --- & 451\,B \\
Per-VM quote & 1.16\,KB & 375\,B \\
Per-task quote & --- & 375\,B \\
\midrule
Total & 3.0\,KB & 3.2\,KB \\
\bottomrule

%% file: data/proof-size-zk-rows.tex
\jwtbench & 86.4\,KB \\
\unsatbench/6 & 106.1\,KB \\
\unsatbench/9 & 112.6\,KB \\
\unsatbench/12 & 112.8\,KB \\
\ssdobenchlp & 112.8\,KB \\
\ssdobenchssdo & 112.8\,KB \\
\bottomrule